\documentclass[english,prc,aps,twocolumn,groupedaddress,nofootinbib,superscriptaddress,longbibliography,floatfix]{revtex4-1}
\usepackage{amsmath,amssymb,bm,graphicx,booktabs,array,longtable}
\usepackage[colorlinks=true,linkcolor=blue,citecolor=blue,urlcolor=blue]{hyperref}
\graphicspath{{figures/}}
\newcommand{\scc}{\sigma_{\rm CC}}
\newcommand{\sn}{\sigma_{\Delta N}}
\newcommand{\skin}{\Delta r_{np}}
\newcommand{\dif}{\mathrm{d}}
\newcommand{\MeV}{\,\mathrm{MeV}}
\newcommand{\fm}{\,\mathrm{fm}}

\begin{document}
\title{Nuclear densities and reaction dynamics in high-energy fragmentation: complementary constraints on neutron skins}
\author{Taslima S.C. Diba}
\email{tdiba@leomail.tamuc.edu}
\affiliation{Department of Physics, East Texas A\&M University, Commerce, Texas 75429, USA}
\author{Carlos A. Bertulani}
\email{carlos.bertulani@gmail.com}
\affiliation{Department of Physics, East Texas A\&M University, Commerce, Texas 75429, USA}
\affiliation{Technische Universit\"at Darmstadt, Institut f\"ur Kernphysik, 64289 Darmstadt, Germany}
\author{Ronaldo V. Lobato}
\affiliation{Centro Brasileiro de Pesquisas F\'isicas, Rua Dr. Xavier Sigaud, 150 - Urca, Rio de Janeiro, Brazil}
\email{lobato@cbpf.br}

\begin{abstract}
Fragmentation at intermediate and relativistic energies probes the overlap of neutron and proton distributions in a manner complementary to electromagnetic charge radii. We examine interaction, reaction, charge-changing and charge-preserving neutron-changing cross sections using 50 charge-radius-selected Skyrme energy-density functionals (EDFs), microscopic radial densities, and a species-resolved abrasion-ablation model. Controlled optical-limit calculations with identical densities distinguish finite nucleon-nucleon range, Pauli suppression, relativistic Fermi averaging, Coulomb deflection and the order of spatial averaging of nucleon survival. Increasing neutron diffuseness while keeping the neutron rms radius fixed modifies primary neutron-changing yields, demonstrating that these yields are not solely neutron-skin observables. Separate direct-code benchmarks quantify intact-projectile excitation and the final channel partition. Results for interaction cross sections have a fractional rms deviation of 4.21\%; systematic charge-changing deficits in calcium and a large neutron-changing deficit in $^{132}$Sn remain. A 50-observation sensitivity analysis beyond the 77 charge radii reduces conditional neutron-skin intervals for selected Ca and Sn isotopes, but experimental availability, reaction-model uncertainty and the local density-response approximation preclude a precision constraint on the symmetry-energy slope. The results identify requirements for separating surface geometry from reaction dynamics with complementary fragmentation measurements.
\end{abstract}
\maketitle

\section{Introduction}
A central objective in nuclear structure is to connect the spatial distributions of protons and neutrons in finite nuclei to the isovector equation of state (EOS). In an isotopic chain, changes in neutron excess alter the balance among symmetry pressure, surface stiffness, shell filling, pairing, and Coulomb repulsion. The neutron-skin thickness is defined by
\begin{equation}
 \skin=r_n-r_p,\quad
 r_q^2=\frac{4\pi}{N_q}\int_0^\infty r^4\rho_q(r)\dif r ,
 \label{eq:skin}
\end{equation}
where $N_n=N$, $N_p=Z$, and $\rho_q$ is the point-nucleon density normalized to $N_q$. The matter radius obeys $r_m^2=(Zr_p^2+Nr_n^2)/A$, so once the proton distribution is fixed, an independent constraint on the matter distribution informs the neutron radius. In particular, $r_{\rm ch}$ is not $r_p$: nucleon electromagnetic form factors, relativistic and spin-orbit effects contribute to the former. 

The nuclear charge radius differs from the rms radius of the point-proton distribution owing to the finite electromagnetic structure of the nucleons and relativistic corrections. In the one-body approximation, the leading low-$q$ relation is given by
\cite{Lu2013,Reinhard2021,Kurasawa2019}
\begin{equation}
 r_{\rm ch}^2 =
 r_p^2
 + r_{p,\rm intr}^2
 + \frac{N}{Z}r_{n,\rm intr}^2
 + r_{\rm DF}^2
 + r_{\rm so}^2,
 \label{eq:charge}
\end{equation}
where $r_p$ is the rms radius of the point-proton
distribution, $r_{p,\rm intr}^2$ and $r_{n,\rm intr}^2$
are the intrinsic mean-square charge radii of the proton
and neutron, respectively, and
$r_{\rm DF}^2=3\hbar^2/(4m_p^2c^2)$
is the Darwin-Foldy correction. Its inclusion must be
consistent with the convention adopted for the nucleon
electromagnetic form factors \cite{Friar1997}.
The spin-orbit contribution $r_{\rm so}^2$ depends on
the occupation of the proton and neutron single-particle
orbitals and can be particularly relevant for isotopic
trends in spin-unsaturated nuclei
\cite{Kurasawa2000,Reinhard2021}.
Two-body electromagnetic charge operators are neglected
in the present expression.

Fragmentation at grazing impact parameters samples the nuclear surface. Interaction cross sections primarily constrain the combined matter geometry; charge-changing cross sections are sensitive to proton attenuation and subsequent charged-particle evaporation; neutron-changing cross sections with projectile charge preserved emphasize the neutron-rich surface. This selectivity motivates neutron-skin studies with radioactive beams \cite{Aumann2017,BertulaniValencia2019,Teixeira2022}. None of the three is a direct measurement of $\skin$. Previous studies quantified reaction corrections and proposed exploiting neutron removal to constrain the symmetry energy. We build on that work by combining charge-radius selection, relativistic momentum-space NN averaging, explicit statistical decay, and a channel-resolved assessment of density and reaction sensitivity.

Our central question is which aspects of the neutron-rich surface can be inferred independently of uncertainties in the reaction dynamics. We contrast the geometric sensitivity of primary abrasion with the redistribution of events among final fragmentation channels. This complements analyses based on parity-violating electron scattering, dipole polarizability, and multi-probe neutron-skin systematics \cite{CREX2022,Birkhan2017,Azizi2026}. We distinguish existing global, locally linearized inference from controlled tests of individual physics mechanisms; the latter are not a new global calibration.

\section{Structure input and reaction channels}
\label{sec:inputs}

\begin{figure*}[t]
\centering
\includegraphics[width=0.80\textwidth]{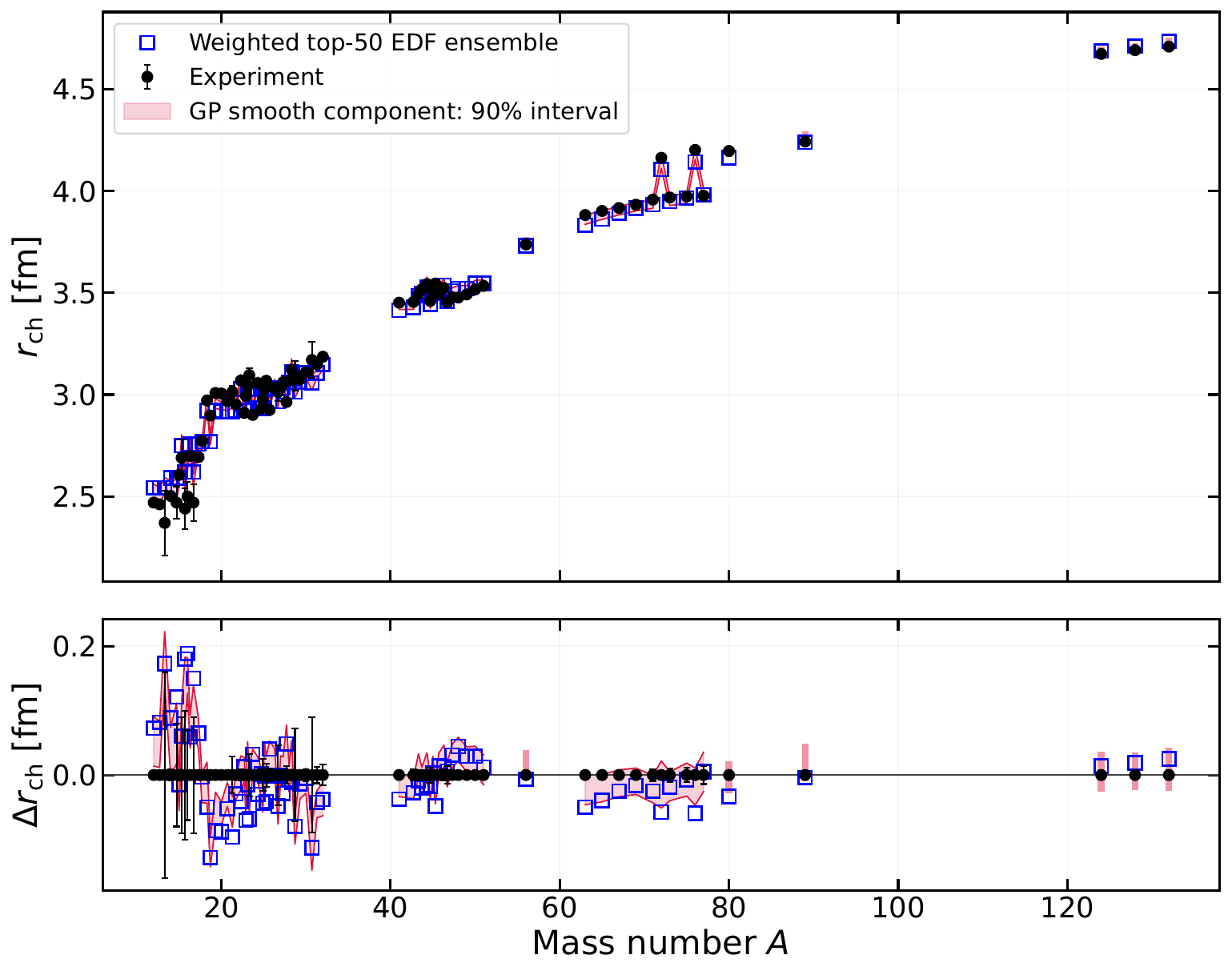}
\caption{Comparison of charge radii for the 77 nuclei. Upper panel: experimental values (filled black circles and reported uncertainties) and unmodified, Bayesian-weighted mean of the 50 selected EDFs (open blue squares). Red shading represents the central 90\% marginal posterior interval of the EDF plus smooth GP discrepancy. Lower panel: theory-minus-experiment residuals; the black circles at zero and their error bars denote the experimental reference, while the blue squares give the unmodified ensemble residual. The red band is a latent smooth-component interval, not a predictive interval for a new measurement; unresolved local model error and observation noise are not included in it. A small horizontal displacement separates nuclei with identical $A$; the bands are not interpolated across large gaps in mass number.}
\label{fig:radii}
\end{figure*}

\subsection{Charge radii}
From a library of 211 named Skyrme EDFs \cite{CompOSE2022,Dutra2012,Baker2026,Azizi2026}, 188 have complete charge-radius predictions for the 77 nuclei (17 elements) used in the benchmark. We use the original point densities calculated using a modified HFBTHO code \cite{Stoitsov2013}, not radius-discrepancy-corrected densities. Measured charge radii encompass elastic electron scattering, muonic spectroscopy and isotope shifts~\cite{Hofstadter1953,deVries1987,Engfer1974,Fricke1995,Otten1989,Kluge2010,Angeli2013,Yordanov2012,GarciaRuiz2016,deGroote2020}. The radius benchmark compared the residuals of all complete EDFs under a common correlated discrepancy, then retained 50 accounting for 96.05\% of its posterior weight. The full list is given in the supplemental material (SM). The selected EDFs have raw radius RMS errors of 0.0597-0.0768 fm; their weighted mean has 0.0610 fm RMS. We use the original microscopic densities in the reaction calculations, not Gaussian Progression (GP)-corrected radii as if they were self-consistent wavefunctions \cite{rasmussen2006gaussian}.

The charge radii are valuable because they restrict isoscalar size and the proton response prior to any fragmentation analysis. However, some radii in light systems may already be inferred from charge-changing cross sections~\cite{Zhao2024}. Such entries must not be treated as independent from the same fragmentation data. The supplied data do not encode all original measurement correlations.  A radius fit alone does not guarantee correct neutron surface widths or separation energies. Charge radii inferred from fragmentation \cite{Zhao2024} cannot be assumed independent of overlapping reaction data. Therefore, numerical results below are conditional on that limitation.

The effective number of contributing EDFs,
$N_{\rm eff}=(\sum_i w_i^2)^{-1}$, where $w_i$ denotes
the normalized posterior probability of model $i$,
is 7.40. This indicates a strong concentration of
posterior probability among a relatively small subset
of the 188 EDFs, rather than a uniform contribution
from the entire ensemble.  The charge-only evidence order appears in Table S1 of SM.  The physical motivation for retaining 50 EDFs is nevertheless sound: an interaction that receives relatively little weight from charge radii alone may describe neutron distributions and fragmentation cross sections particularly well.

Figure \ref{fig:radii} shows the 77 measured charge radii, the raw EDF-weighted predictions, and latent Gaussian-process discrepancy-adjusted intervals (residual panel; 90\%). The experimental values are shown as filled circles with their reported uncertainties, while a Bayesian-weighted mean of the 50 selected EDFs is shown as open squares. The shading represents the central 90\% marginal posterior interval of the EDF plus smooth GP discrepancy. In the lower panel we show theory-minus-experiment residuals; the black circles at zero and their error bars denote the experimental reference, while the blue squares give the unmodified ensemble residual. The red band is a latent smooth-component interval, not a predictive interval for a new measurement; unresolved local model error and observation noise are not included in it. A small horizontal displacement separates nuclei with identical $A$; the bands are not interpolated across large gaps in mass number.

\subsection{Measured reaction channels}

We define $\sigma_I$ as a change in projectile identity, $\sigma_R$ as the nonelastic reaction cross section, $\scc$ as projectile charge change, and $\sn$ as neutron loss without charge change (not inclusive neutron removal irrespective of charge and not exclusive one-neutron knockout). In the projectile-loss model, charge pickup and charge exchange are omitted.  The adopted experimental set has 50 observations at 44 distinct kinematics: 17 $\sigma_I$, 19 $\sigma_R$, 11 $\scc$, and three $\sn$.  Energies exceed 100 MeV/u; targets include carbon, hydrogen and iron (natural iron represented by $^{56}$Fe). With the exception of two proton-target measurements,
all reactions involve $^{12}$C as either the target or
the projectile, thereby reducing systematic variations
associated with different collision partners. The full list of experimental data is provided in the SM \cite{Kox1987,Takechi2010,Tanaka2020,Tanaka2022,Yamaguchi2008,Ishitani2024,Schindler2017}.  This set is not intended to be exhaustive, but to provide a representative selection of experimental measurements and how they can be used to constrain nuclear density distributions inferred from theoretical models.

For deformed nuclei, the radial input is the angle-averaged density. Averaging densities before computing survival is not equivalent to averaging cross sections over explicit orientations. This approximation and the treatment of weak binding are particularly relevant to Ne. Structural variations are described by $\delta r_p$, $\delta\skin$ and $\delta K_n,\delta K_p$, with $K_q=\langle r^4\rangle_q/\langle r^2\rangle_q^2$. A normalized fourth moment is a diagnostic of density shape, not a unique surface diffuseness.

\section{Reaction dynamics}
\label{sec:model}
\subsection{Species-resolved attenuation}
Let $T_{qX}(s)=\int\rho_{qX}(\sqrt{s^2+z^2})\dif z$ ($X=P,T$) be the thickness, normalized to $N_{qX}$ and $q=n$ (neutron) or  $p$ (proton). The NN transverse profile is
\begin{equation}
 g_{NN}(s)=\frac{e^{-s^2/(2\beta_{NN})}}{2\pi\beta_{NN}},
 \quad \widetilde g_{NN}(k_\perp)=e^{-\beta_{NN}k_\perp^2/2}.
\end{equation}
Its radial rms range is $\sqrt{2\beta_{NN}}$. The opacity at projectile transverse coordinate $\bm s$ is defined by
\begin{equation}
 \tau_q(\bm b,\bm s)=\sum_{q'}\sigma_{qq'}^{\rm eff}(b,E)
 (g_{NN}*T_{q'T})(\bm b-\bm s).
\end{equation}
The leading-order absorptive part of the eikonal phase, averaged
over projectile nucleons of species $q$, is defined by
\begin{equation}
 2\chi_q^{(0)}(b)=
 \frac{1}{N_{qP}}\int \dif^2s\,
 T_{qP}(s)\tau_q(\bm{b},\bm{s}).
\end{equation}
The superscript $(0)$ indicates that higher-order eikonal corrections have not yet been included. It does not imply that finite-range, Fermi-motion, or Pauli-blocking corrections are absent from the effective NN interaction entering $\tau_q$.
 The notation $g_{NN}*T_{q'T}$ denotes a two-dimensional convolution of the finite-range nucleon–nucleon interaction profile with the target thickness function.
 The densities entering the medium corrections, such as Pauli blocking and Fermi motion, are averaged over the collision geometry.
 
The optical-limit prescription in the global model is $p_q=\exp(-2\chi_q)$, where higher-order corrections are added to the leading absorptive part of the eikonal phase $\chi_q^{(0)}(b)$. An alternative independent-particle abrasion prescription \cite{Glauber1959,Teixeira2022} averages survival rather than opacity:
\begin{align}
 p^{\rm av}_q(b)&=\exp[-\langle\tau_q\rangle_q],\\
 p^{\rm loc}_q(b)&=\langle e^{-\tau_q}\rangle_q,\quad
 \langle f\rangle_q=\frac{1}{N_{qP}}\int T_{qP}f\dif^2s .
 \label{eq:survival}
\end{align}

Since $f(x)=e^{-x}$ is a convex function, {\it Jensen's
inequality}~\cite{Jensen1906} implies
$
 p_q^{\rm loc}
 =\left\langle e^{-\tau_q}\right\rangle_q
 \geq e^{-\langle\tau_q\rangle_q}
 =p_q^{\rm av}.
$
Thus, averaging the local survival probability rather
than the opacity leads to a larger nucleon survival
probability and, consequently, a smaller total primary
abrasion cross section.
We compare the prescriptions at fixed free NN interaction below.

The projectile survival against abrasion is $P_0=p_p^Zp_n^N$. For independent binomial abrasion of $x$ neutrons and $y$ protons,
\begin{align}
 P_{xy}(b)&={N\choose x}{Z\choose y}
 p_n^{N-x}(1-p_n)^x  p_p^{Z-y}(1-p_p)^y,\\
 \sigma_{xy}^{(0)}&=2\pi\int_0^\infty b\dif b\,P_{xy}(b),
 \label{eq:binom}
\end{align}
for $(x,y)\ne(0,0)$, where the probabilities are evaluated on the Coulomb-deflected trajectory.  Independent binomial sampling neglects correlations, explicit nucleon exchange, diffraction structure and dynamical deformation; such effects are most relevant for weak binding, light nuclei, and very peripheral scattering.

The disjoint primary channels are
\begin{align}
 \sigma_{\rm abr}&=2\pi\int b\dif b\,(1-p_p^Zp_n^N),\\
 \scc^{(0)}&=2\pi\int b\dif b\,(1-p_p^Z),\\
 \sn^{(0)}&=2\pi\int b\dif b\,p_p^Z(1-p_n^N).
 \label{eq:primary}
\end{align}
At fixed proton survival, decreasing $p_n$ enhances $\sn^{(0)}$; decreasing $p_p$ instead suppresses it. Density modifications need not increase every channel even if they increase total absorption.

For small variations about reference survival probabilities, the differential sensitivities follow directly. For example
\begin{align}
 \delta\sn^{(0)}=2\pi\int b\dif b\,\big[
&Zp_p^{Z-1}(1-p_n^N)\delta p_p
 -Np_p^Zp_n^{N-1}\delta p_n\big].
 \label{eq:nsens}
\end{align}
In the peripheral window with substantial proton survival, an increase in the neutron opacity ($\delta p_n<0$) enhances neutron loss. The proton term decreases the neutron-only yield when proton absorption increases. Hence a more diffuse neutron surface can raise $\sn$, while a purely increased proton radius can suppress the same channel even if $\sigma_I$ increases. This is why measuring only the total cross section is insufficient.

\subsection{NN medium and trajectory corrections}
The free $pp$ ($nn$ by charge symmetry) and $pn$ interactions follow the parametrization of Ref.~\cite{BertulaniDeConti2010}; the implemented fits are given in the SM. Here we introduce a  medium modification to scale the original Pauli blocking factor $S_0$ by
\begin{align}
 S_P&=1-\alpha_P(E,I)(1-S_0),\\
 \alpha_P&=\big[1+\exp(-\beta_0-\beta_E\ln(E/E_0)-\beta_I I)\big]^{-1},
 \label{eq:pauli}
\end{align}
with $E_0=250$ MeV/u, $I=(N-Z)/A$, and $\beta_0=\ln[\alpha_{250}/(1-\alpha_{250})]$. $\alpha_{250}$ is the reference suppression multiplier at 250 MeV/u for an isospin-symmetric projectile, not for arbitrary $I$ which always refers to the projectile asymmetry. The fitted $\beta_E$ controls a multiplier of the original suppression, not the absolute energy dependence of the in-medium cross section.

Another important modification is the treatment of Fermi
motion. We replace the prescription adopted previously
with a relativistic momentum-space averaging of the free
NN cross sections. Within the local-density approximation,
the intrinsic nucleon momenta are distributed according to
normalized zero-temperature Fermi spheres,
\begin{equation}
 f_{qX}(\boldsymbol{p};r)
 =
 \frac{3}{4\pi p_{F,qX}^{3}(r)}
 \Theta\left(p_{F,qX}(r)-|\boldsymbol{p}|\right),
\end{equation}
where $X=P,T$ denotes the projectile or target and
$q=p,n$ denotes the nucleon species. The local Fermi
momenta are obtained from the microscopic point-nucleon
densities calculated with each EDF,
$
 p_{F,qX}(r)
 =
 \hbar\left[3\pi^2\rho_{qX}(r)\right]^{1/3}.
$
The proton and neutron Fermi momenta are thus determined
separately, without introducing an additional adjustable
momentum scale.

The projectile intrinsic momentum $\boldsymbol{p}_1^*$
is sampled in the projectile rest frame, whereas the
target momentum $\boldsymbol{p}_2$ is sampled in the
target rest frame. The asterisk denotes quantities
evaluated before boosting the projectile nucleon into
the target rest frame. Taking the beam direction along
the $z$ axis and using units with $c=1$, the intrinsic
projectile nucleon four-momentum is
$
 p_1^{*\mu}
 =
 \left(\sqrt{m^2+|\boldsymbol{p}_1^*|^2},
 \boldsymbol{p}_1^*\right),
$
where $m$ is the nucleon mass. The Lorentz transformation
to the target rest frame is given by
$
 p_1^0 = \gamma(p_1^{*0}+vp_{1z}^*),$ 
$ p_{1z} = \gamma(p_{1z}^*+vp_1^{*0}),$ 
 $\boldsymbol{p}_{1\perp}
 = \boldsymbol{p}_{1\perp}^*,
$
where
$
 \gamma=1+{E}/{m},
 $ 
$ v=\sqrt{1-\gamma^{-2}},$ 
and $E$ is the incident kinetic energy per nucleon.
The target nucleon four-momentum is
$p_2^\mu=(\sqrt{m^2+|\boldsymbol{p}_2|^2},
\boldsymbol{p}_2)$.

The equivalent NN laboratory kinetic energy and the
relativistic flux correction are, respectively,
$
 E_{12}=({p_1\cdot p_2-m^2})/{m},$ 
and
$
 F_{12}
 =
 {\sqrt{(p_1\cdot p_2)^2-m^4}}/
 {p_1^0p_2^0v},
$
where the scalar product is evaluated with the metric
signature $(+,-,-,-)$. The flux factor accounts for the
relative collision flux of the two moving nucleons
with respect to that of the incident beam.

The fully Fermi-averaged free NN cross section is
\begin{equation}
 \overline{\sigma}_{qq'}={}
 \int d^3p_1^*\,d^3p_2\,
 f_{qP}(\boldsymbol{p}_1^*)
 f_{q'T}(\boldsymbol{p}_2)
 F_{12}\,
 \sigma_{qq'}^{\rm free}(E_{12}).
\end{equation}
The dependence on the local densities is implicit.
In the limit of vanishing projectile and target Fermi
momenta, $E_{12}=E$, $F_{12}=1$, and the expression
reduces to the unaveraged free NN cross section.

The effective NN cross section entering the attenuation
calculation is parametrized as
\begin{equation}
 \sigma_{qq'}^{\rm eff}
 =
 S_P\left[
 (1-\lambda_F)\sigma_{qq'}^{\rm free}(E)
 +\lambda_F\overline{\sigma}_{qq'}
 \right].
\end{equation}
Here $0\leq\lambda_F\leq1$ is a phenomenological
interpolation parameter between the unaveraged
($\lambda_F=0$) and fully Fermi-averaged
($\lambda_F=1$) free NN cross sections. It is not a
fundamental physical strength of Fermi motion and
does not rescale the microscopic Fermi momenta.
Intermediate values provide a diagnostic of the
sensitivity to the adopted momentum-averaging
prescription.

The factorization of Pauli suppression and Fermi
averaging is an approximation. A fully consistent
in-medium collision integral would incorporate
final-state Pauli occupation factors within the
momentum and scattering-angle integrations.
Consequently, the fitted value of $\lambda_F$ should
not be interpreted as an independent measurement of
the magnitude of intrinsic nucleon motion.

We also include the higher-order Wallace expansions \cite{Wallace1971,Wallace1973,Teixeira2022}, leaving its full specification to the SM. Also in the SM we discuss how the Coulomb trajectory map $b\mapsto a_C+\sqrt{a_C^2+b^2}$, with $a_C=\lambda_C Z_PZ_Te^2/(2\gamma E_{\rm cm}^{\rm app})$ and $E_{\rm cm}^{\rm app}=EA_PA_T/(A_P+A_T)$, reduces collision overlap. 

\subsection{Excitation and statistical decay}
Collective nuclear excitation can produce particle-emitting states without primary abrasion. Our prescription for the  excitation of E2 modes, namely, Isoscalar Giant Quadrupole Resonances  (ISGQR) uses $E_Q=62 A_P^{-1/3}$ MeV and deformation length $\delta_2^2=(8\pi/3)(20.7\,\mathrm{MeV\,fm^2})/(A_P E_Q)$. In the sudden nuclear quadrupole excitation prescription, the leading eikonal phase $\chi_q^{(0)}$ gives the dimensionless mean
\begin{equation}
 q_Q(b)=\big[\kappa_Q\delta_2
 (Z_P\chi_p^{(0)\prime}+N_P\chi_n^{(0)\prime})\big]^2 .
 \label{eq:correctedq}
\end{equation}
The coefficient $\kappa_Q$ scales the amplitude, so the first-order strength scales as $\kappa_Q^2$. As shown in the SM, this prescription is analogous to the Bohr--Mottelson
model of collective surface vibrations \cite{BohrMottelson1975}.

For the electromagnetic electric dipole E1 contribution we use an equivalent-photon integral \cite{BertulaniBaur1988} with centroid $E_D=31.2A_P^{-1/3}+20.6A_P^{-1/6}$ MeV and integrated strength $60 f_{E1}N_PZ_P/A_P$ MeV mb. The fitted dimensionless $f_{E1}$ scales the integrated strength, without changing its centroid. The  local mean $q_C(b)$ and the Poisson mode weights are given in the SM. The combined nuclear and Coulomb excitation cross section
of projectiles surviving the abrasion stage without nucleon
removal is given by
\begin{equation}
 \sigma_{\rm exc}=\int_0^\infty 2\pi b\dif b\,
 p_p^Zp_n^N\left[1-e^{-q_Q-q_C}\right].
 \label{eq:exc}
\end{equation}

$q_Q$ and $q_C$ denote the nuclear quadrupole and
Coulomb excitation strengths, respectively. An important modification of traditional methods \cite{BertulaniBaur1988,BertulaniValencia2019,Teixeira2022} is that the exponential
prescription assumes statistically independent excitation
mechanisms, accounts for the probability of simultaneous
nuclear and Coulomb excitation without double counting,
and neglects interference between the corresponding
excitation amplitudes. It reduces to the standard prescriptions when  $q_Q\ll 1$ and $q_C\ll 1$. Subsequent particle emission from
the excited projectile is treated in the evaporation stage. 

\subsection{Abrasion-ablation}
Following the abrasion-ablation picture \cite{Carlson1995}, the mean excitation energy of a neutron-abraded prefragment is $\bar E_x^*=x\epsilon(A_P,I_P)$, with
\begin{equation}
 \epsilon=\epsilon_{48,0.15}+\epsilon_A(A^{-1/3}-48^{-1/3})+
 \epsilon_I(I-0.15).
 \label{eq:eps}
\end{equation}
The model uses a gamma-family excitation spectrum $h_x(E^*)$ with an input shape parameter; charged evaporation is sensitive to its high-energy tail, not simply to $\bar E_x^*$. Particle separation energies use AME2020 \cite{WangAME2020}; Weisskopf--Ewing widths \cite{Weisskopf1937,WeisskopfEwing1940} combine inverse cross sections, level densities and gamma competition. For a particle $j$ of reduced mass $\mu_j$, spin $s_j$, separation energy $S_j$ and kinetic energy $t$,
\begin{equation}
 \frac{\dif\Gamma_j}{\dif t}=
 \frac{(2s_j+1)\mu_j}{\pi^2\hbar^2}t\sigma_j^{\rm inv}(t)
 \frac{\rho_d(U-S_j-t)}{\rho_p(U)} .
\end{equation}
Subbarrier charged-particle penetrability and the complete cascade prescription are detailed in the SM. Low level densities, discrete states, missing masses and unresolved probability tails limit the statistical description.

Let $C_x=\int h_x B_{CC}\dif E^*$ be the integrated probability that an initially neutron-only abrasion event subsequently loses charge, and $U_x$ an unresolved branch. The resolved final channels are
\begin{align}
 \scc&=\scc^{(0)}+\sum_{x\ge1}\sigma_{x0}^{(0)}C_x+\sigma_{\rm exc}^{CC},\\
 \sn&=\sum_{x\ge1}\sigma_{x0}^{(0)}(1-C_x-U_x)+\sigma_{\rm exc}^{N}.
 \label{eq:final}
\end{align}
For complete disjoint projectile channels $\sigma_I=\scc+\sn$ and $\sigma_R=\sigma_I+\sigma_{\gamma\text{-only}}$. Experimental $\sigma_R$ can include other processes (e.g., target excitation). At fixed primary and collective yields, varying $C_x$ redistributes strength between final channels but cannot increase total abrasion strength.

\section{Controlled tests of reaction and density physics}
\label{sec:tests}
\begin{figure*}[t]
\centering
\includegraphics[width=.94\textwidth]{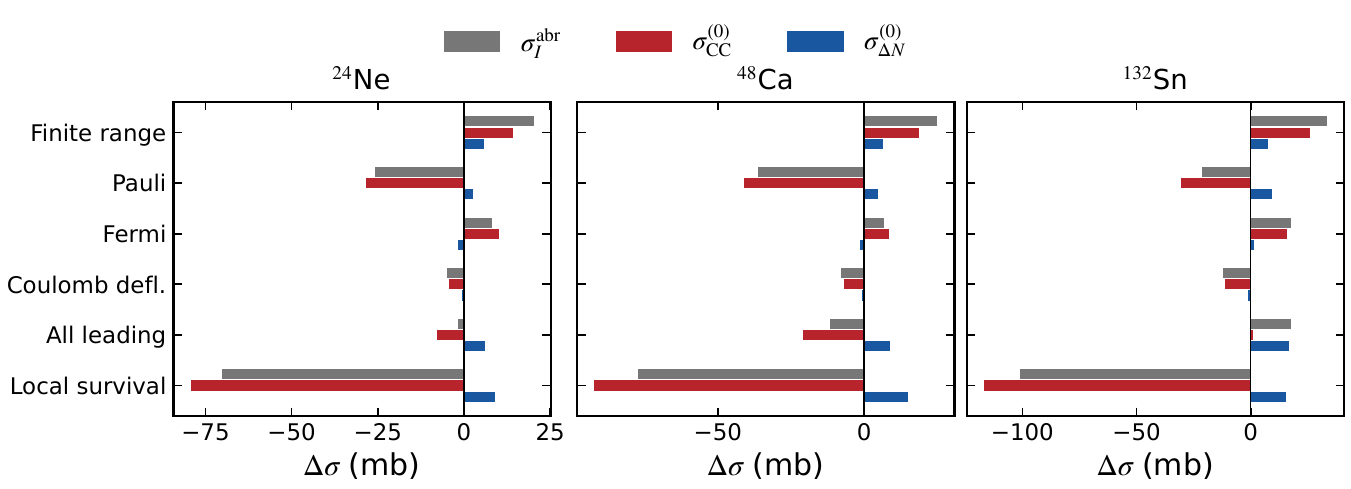}
\caption{Independent optical-limit calculations with fixed SkI4 projectile and carbon target densities for $^{24}$Ne (240 MeV/u), $^{48}$Ca (280 MeV/u), and $^{132}$Sn (443 MeV/u). Changes of the primary total and two disjoint components relative to free NN scattering with finite range $\beta_{NN}=0.10$ fm$^2$. Each correction is applied separately except the combined leading result (finite range, Pauli, Fermi and Coulomb). The finite-range bar is the free finite-range minus free zero-range result; local survival uses the second prescription in Eq.~(\ref{eq:survival}). No excitation, higher-order eikonal term or evaporation enters these tests.}
\label{fig:corrections}
\end{figure*}
\begin{figure*}[t]
\centering
\includegraphics[width=.94\textwidth]{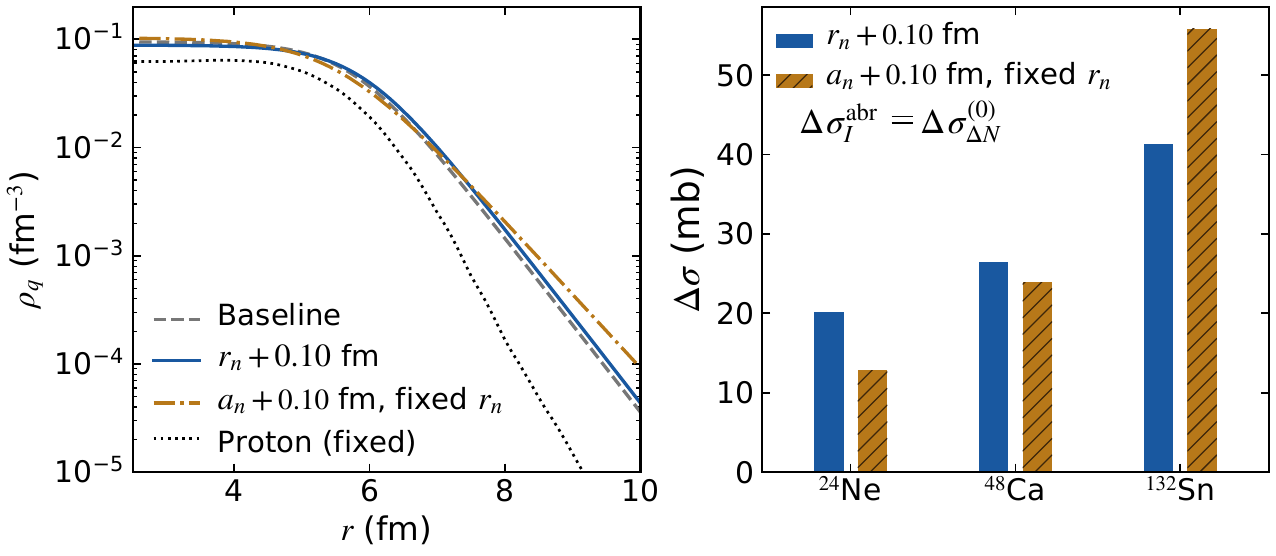}
\caption{Independent primary-abrasion sensitivity at fixed proton density. The neutron reference density is a normalized two-parameter Fermi (2pF) profile matching the second and fourth moments of the native SkI4 density. The radius perturbation increases $r_n$ by 0.10 fm at fixed diffuseness $a$; the shape perturbation increases $a$ by 0.10 fm while adjusting the half-density radius to preserve $r_n$. Left: $^{132}$Sn neutron density profiles. Right: changes of $\sigma_{\rm abr}$ and $\sigma_{\Delta N}^{(0)}$, which coincide because $\sigma_{\rm CC}^{(0)}$ is unchanged. These finite perturbations are illustrative, not posterior uncertainty intervals. The energies of the three reactions are the same as in Figure \ref{fig:corrections}.}
\label{fig:shape}
\end{figure*}

We isolate the leading attenuation mechanisms using identical microscopic densities in an independent optical-limit integration. The controls are $\alpha_P=\lambda_F=0.5$, $\lambda_C=0.75$, and $\beta_{NN}=0.10$ fm$^2$ when applicable. Our numerical integrations converge to better than 1 mb upon changing the transverse spacing from 0.10 to 0.075 fm and doubling the momentum integration samples. Figure~\ref{fig:corrections} shows that introducing the finite range of the NN interaction increases total primary abrasion by 20, 25, and 33 mb for Ne, Ca, and Sn; Pauli suppression reduces it by 26, 36, and 21 mb relative to the finite-range free result. Fermi averaging increases total absorption by 8, 7, and 18 mb, whereas Coulomb deflection reduces it by 5, 8, and 12 mb. These are energy- and density-dependent differences, not universal correction factors. In particular, Pauli blocking need not reduce the neutron-only yield: enhanced proton survival also permits more neutron-only events. The combined leading correction is not in general the sum of individual effects.

The choice of survival prescription makes an even larger difference. With free finite-range NN interactions, replacing the exponential of the mean opacity by the mean exponential reduces absorption by 70, 77, and 101 mb, respectively, while increasing the neutron-only cross section by 9, 15, and 16 mb. This is a consequence of Eq.~(\ref{eq:survival}), not evidence that either prescription is quantitatively exact. The sign of the total change follows Jensen's inequality; the neutron-only sign is a numerical result of competing proton and neutron survival.

The shape test in Fig.~\ref{fig:shape} separates neutron size from surface profile. Increasing $r_n$ by 0.10 fm increases $\sn^{(0)}$ by 20, 26, and 41 mb in Ne, Ca, and Sn, respectively. At unchanged $r_n$, increasing the diffuseness by 0.10 fm gives changes of 13, 24, and 56 mb. Even the relative ordering of the two responses depends on the isotope. In neutron-rich Sn, the shape response can be larger than the radius response. The primary CC cross section does not respond to these particular perturbations because the proton density and free NN input are fixed; a medium correction dependent on the neutron density or subsequent decay can change this conclusion for the final CC yield. The result establishes a concrete radius-shape degeneracy. A normalized fourth moment provides a useful independent coordinate but cannot represent all changes of the density tail.

A separate matched full calculation evaluates the changes caused by the higher-order phase and nuclear excitation. In this benchmark, all other model parameters are fixed (see SM). For the three systems, the  intact-projectile excitation cross sections amount to 30.0 mb, 27.1 mb, and  33.6 mb, respectively. For $^{132}$Sn the nuclear-only and electromagnetic-only contributions are about 16.2 and 17.2 mb. The response to the diffuseness perturbation at constant neutron radius is approximately 37\% larger than that obtained from increasing the neutron radius alone.
This means that an analysis based solely on the correlation between $\sigma_{\Delta N}$ and $\Delta r_{np}$ may attribute effects of surface diffuseness to neutron-skin thickness.The excitation result depends sensitively on the transition amplitude, the sudden approximation, and decay branching. It must not be added as a particle-changing cross section without the corresponding decay calculation. 

\section{Cross sections and isotope-chain systematics}
\label{sec:results}
\begin{figure*}[t]
\centering
\includegraphics[width=.98\textwidth]{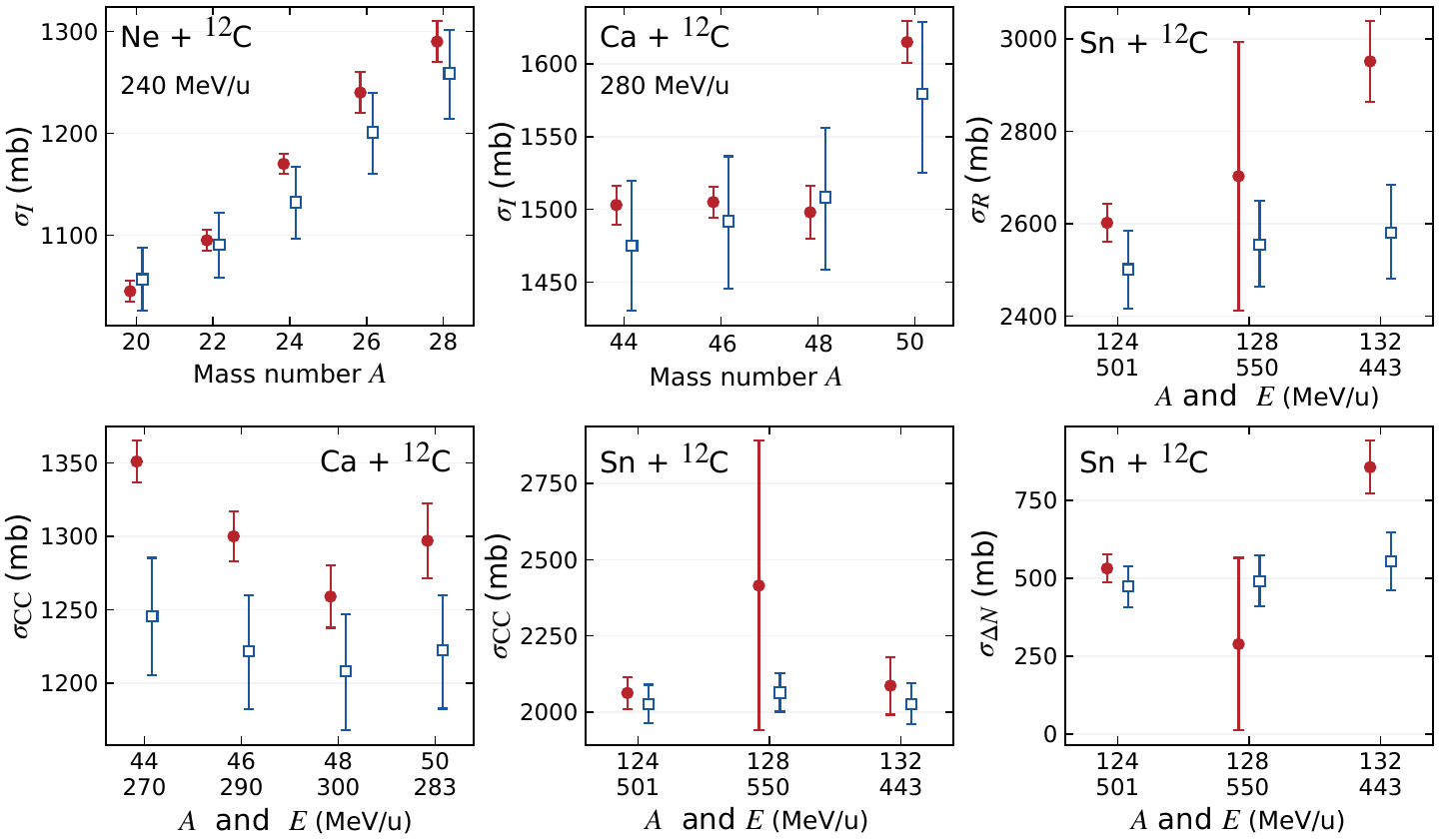}
\caption{Experimental (solid circles) and model predictions (open squares) for selected Ne, Ca and Sn isotopes on $^{12}$C. Model symbols are posterior means including linearized continuous structure shifts (bars: central 95\% intervals of the calculated cross sections); experimental bars are adopted measurement errors. Energies differ between channels and between Sn isotopes; calcium interaction and CC data cannot generally be subtracted.}
\label{fig:chains}
\end{figure*}
For a given projectile-target combination and beam
energy, the response of the cross section to small
variations of the nuclear densities is approximated by
\begin{equation}
 \sigma_c(m,\bm{\vartheta},\bm{d})\simeq
 \sigma_c^{\rm ref}(m,\bm{\vartheta})+
 \sum_{X=P,T}\sum_{k=1}^{4}
 J_{c,Xk}(m,\bm{\vartheta})d_{Xk},
 \label{eq:response}
\end{equation}
where $c$ labels the observable
($\sigma_I$, $\sigma_R$, $\sigma_{\rm CC}$, or
$\sigma_{\Delta N}$), $m$ denotes the EDF, and
$\bm{\vartheta}$ represents the reaction-model parameters.
The reference cross section $\sigma_c^{\rm ref}$ is
calculated with the original microscopic EDF densities.
For each collision partner ($X=P,T$), the four
density-variation coordinates are
\begin{equation}
 \bm{d}_X=
 (\delta r_{p,X},\delta\Delta r_{np,X},
 \delta K_{n,X},\delta K_{p,X}),
\end{equation}
where $\Delta r_{np}=r_n-r_p$ and
$
 K_q={\langle r^4\rangle_q}/
 {\langle r^2\rangle_q^2}$, $q=n,p$.
Here $\langle r^j\rangle_q$ denotes the $j$th radial
moment of the corresponding normalized nucleon density.
The dimensionless quantity $K_q$ characterizes the
density shape independently of an overall radial scaling.
The Jacobian elements
\begin{equation}
 J_{c,Xk}(m,\bm{\vartheta})=
 \left.
 \frac{\partial\sigma_c}{\partial d_{Xk}}
 \right|_{\bm{d}=0}
\end{equation}
quantify the sensitivity of each reaction observable
to variations of the projectile and target densities
at fixed reaction-model parameters.
The derivatives were tested for local perturbations of 0.02 fm (radii) or 0.02 (normalized moments), for SkI4 and SAMi. Larger shifts and other EDFs require nonlinear validation. The Table S3 in the SM gives the coefficient table. The SM also describes the uncertainty treatment.

For the 50 screened observations, an unweighted fractional RMS diagnostic,
\begin{equation}
 D_c=\left[\frac{1}{n_c}\sum_{i\in c}
 \left(\frac{\widehat\sigma_i-\sigma_i^{\rm exp}}{\sigma_i^{\rm exp}}\right)^2\right]^{1/2},
\end{equation}
gives 4.21, 4.82, 5.86 and 45.62\% for the medians of $\sigma_I,\sigma_R,\scc,\sn$, respectively. This diagnostic is neither a likelihood statistic nor an out-of-sample test. In particular, neutron-changing information comes from only three measurements. 

Figure~\ref{fig:chains} illustrates the complementary
information provided by the different fragmentation
observables along the Ne, Ca, and Sn isotopic chains.
While the interaction cross sections are generally
well reproduced, the systematic underestimation of
the charge-changing cross sections in calcium and
the pronounced neutron-changing discrepancy in
$^{132}$Sn reveal limitations that cannot be identified
from the interaction cross sections alone. These
differences provide a means of discriminating between
the effects of nuclear geometry, primary nucleon removal,
collective excitation, and subsequent particle evaporation,
as discussed below.
\begin{figure*}[t]
\centering
\includegraphics[width=.94\textwidth]{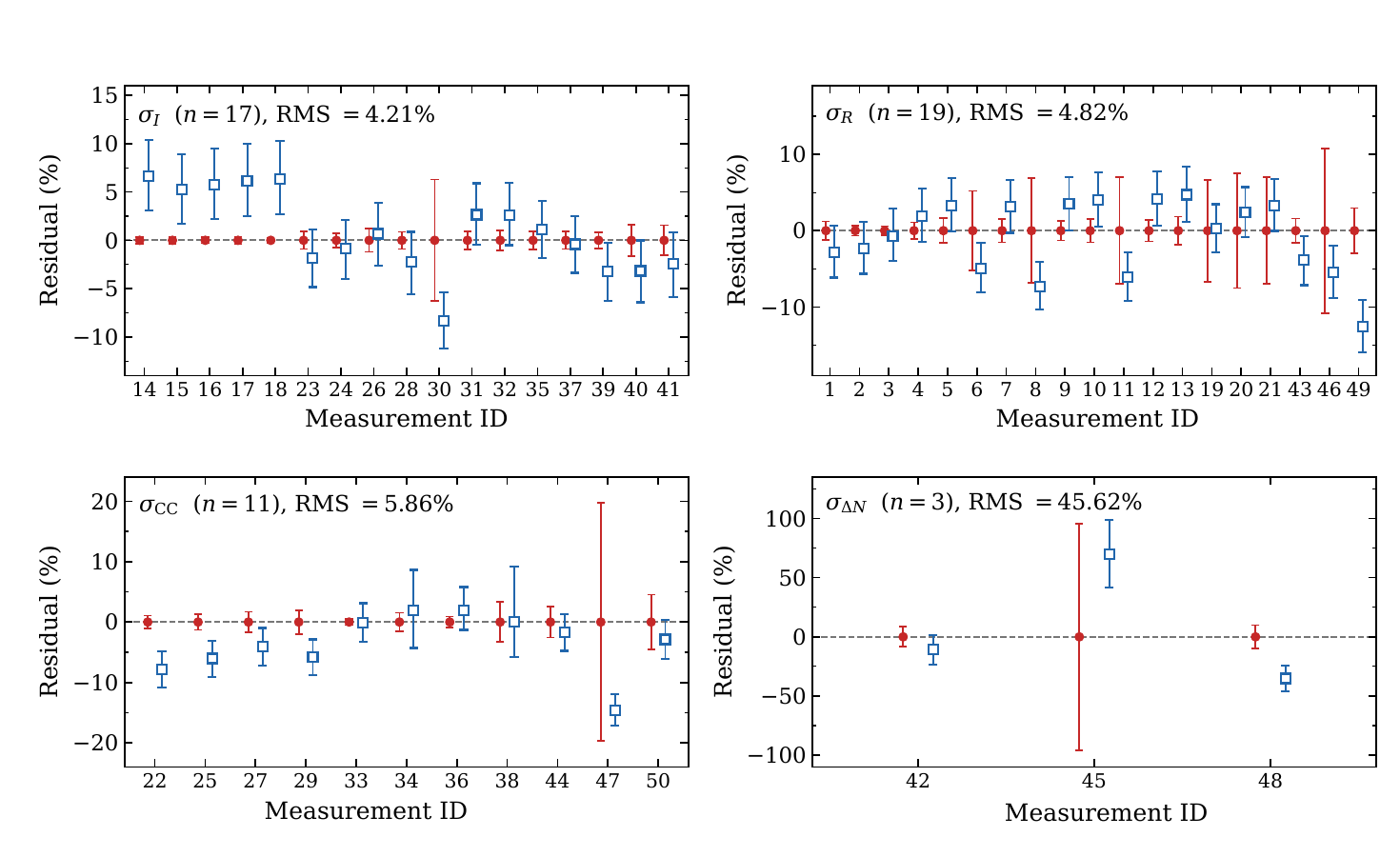}
\caption{Fractional residuals between theoretical and experimental
cross sections for the 50 observations listed in Table S2 of the
Supplemental Material. The open blue squares represent the
posterior means, with error bars indicating
central 95\% credible intervals. The filled red circles at zero
represent the experimental reference values, with their
reported uncertainties. The horizontal axes identify the
corresponding measurement IDs in Table S2. The fractional
rms deviations are indicated in each panel.
Note the different vertical scales.}
\label{fig:global_residuals}
\end{figure*}

Figure~\ref{fig:global_residuals} presents the fractional
residuals for the complete set of 50 retained experimental
observations. While interaction cross sections are reproduced
with a fractional rms deviation of 4.21\%, larger systematic
deviations are observed for the charge-changing and
neutron-changing channels. In particular, the systematic
underestimation of the calcium charge-changing cross sections
and the large neutron-changing residual for $^{132}$Sn reveal
limitations of the reaction model that are not apparent from
the interaction cross sections alone.

\subsection{Calcium and neon}
The calcium interaction data~\cite{Tanaka2020} are nearly constant for $^{44,46,48}$Ca (1503, 1505, 1498 mb), increasing to 1615 mb at $^{50}$Ca. The theoretical means (1475, 1492, 1508, 1579 mb) reproduce the broad feature but underestimate the measured 117 mb increase beyond the $N=28$ shell closure by about 46 mb. The abrupt change is compatible with the spatial extension of added neutrons and a rearrangement of the surface beyond the closure, not necessarily an increase of the neutron rms radius alone. 

In striking contrast, the CC yields for $^{44,46,48,50}$Ca are underpredicted by about 105, 78, 51 and 74 mb, respectively~\cite{Tanaka2022}. Independent charge radii restrict an arbitrary enlargement of the proton distribution. Charged evaporation from neutron-abraded prefragments, changes in proton surface shape, collective excitation, and the underlying attenuation must be distinguished. Tanaka \emph{et al.} \cite{Tanaka2022} showed the importance of charged evaporation after neutron removal. We tested this idea and isolated the effect of charged evaporation and performed a benchmark for $^{48}$Ca at 300 MeV/u. The primary CC cross section is 1202 mb, and the final channel (with bounds from unresolved branch allocations) is 1230-1235 mb, compared with 1259 mb measured. This illustrates the magnitude of nonprimary contributions, but does not uniquely isolate them or establish that the evaporation prescription has been validated. Simultaneous primary and final isotope distributions or exclusive decay information would provide a much stronger test.

The preliminary neon interaction series at a common beam energy (240 MeV/u) and for a common target~\cite{Takechi2010} reduces the freedom of energy-dependent corrections to imitate changes along the chain. The observed increase from 1045 mb ($^{20}$Ne) to 1290 mb ($^{28}$Ne) is broadly followed by our calculations (1057 to 1259 mb). For $^{24,26}$Ne, the predictions (1132 and 1201 mb) fall below the adopted data (1170 and 1240 mb). The treatment of the experimental uncertainties and theoretical predictions remains preliminary; explicit orientation averaging and weak-binding tails merit attention before interpreting these deviations as neutron-skin effects.

\subsection{Tin and the neutron-only deficit}
For $^{132}$Sn the measured $\sigma_R=2952\pm87$ mb, $\scc=2086\pm95$ mb, and $\sn=857\pm85$ mb compare with our theoretical means 2581, 2026 and 555 mb. The approximate closure of the measured channels, $2086+857=2943$ mb, does not establish that they are statistically independent. The definition of the neutron-only channel and experimental covariance require verification~\cite{Schindler2017}. In the direct calculation using the revised reaction model at fixed densities, $\sigma_R\simeq2592$ mb, the final CC yield is 2048--2049 mb and the final neutron-only yield 543.6--544.0 mb. Thus a deficit of approximately 313 mb in the neutron-only channel persists; neither the small change of primary absorption nor the correction to intact excitation is sufficient. The bounds are channel-allocation bounds, not statistical intervals.

At fixed total particle-changing yield, shifting events from CC to neutron-only necessarily decreases CC by the same amount; this is inconsistent with the already underestimated CC central value if invoked as the sole explanation. The shape test indicates that increasing $r_n$ or diffuseness by 0.10 fm alone gives primary changes of order 40--60 mb, far smaller than the deficit. A linear extrapolation to several such perturbations is not justified. This discrepancy therefore flags a physical and experimental problem rather than demonstrating a large neutron skin. Independent measurements of charge loss with identified neutron multiplicity, charge-preserving isotope production, inelastic scattering, and their common normalization are particularly valuable in tin.

\section{Complementarity with neutron-skin probes}
\begin{figure}[t]
\centering
\includegraphics[width=.48\textwidth]{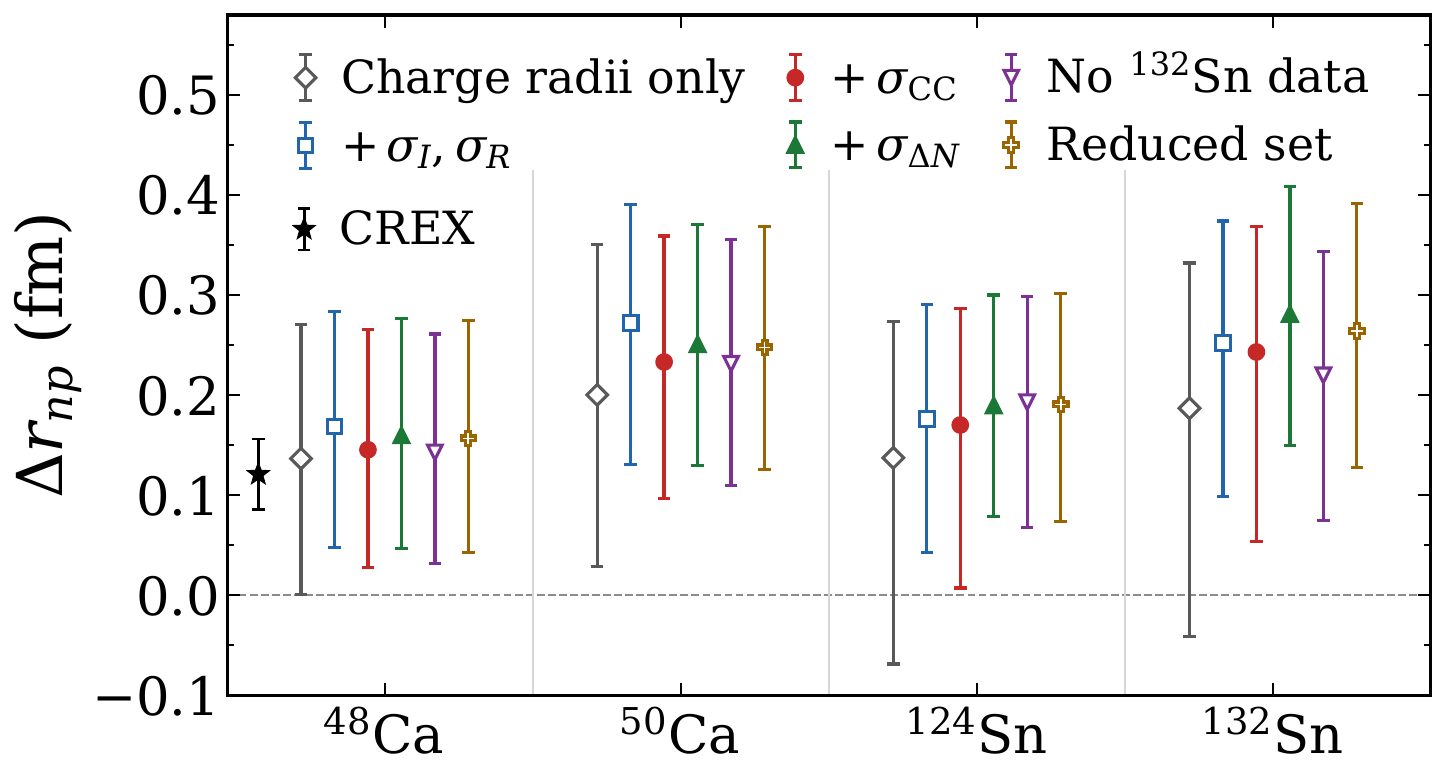}
\caption{Conditional incremental constraints on point neutron skins from our theoretical analysis. Medians and central 95\% credible intervals use the same 50 EDFs and reference structure priors: 77 charge radii alone, plus 33 interaction/reaction entries, plus 11 CC entries, and plus three neutron-changing entries. Sensitivities omit all three $^{132}$Sn entries or omit three inclusive Sn reaction and two hydrogen-target mirror CC entries. The CREX error bar is the experimental and model uncertainties combined in quadrature (one standard deviation), shown only for $^{48}$Ca, not included in the fit~\cite{CREX2022}.}
\label{fig:incremental}
\end{figure}
Holding the charge-radius constraint fixed, the successive addition of reaction observables tests whether they provide complementary information. Figure~\ref{fig:incremental} shows results from the separate 50-observation of selected experimental data, using explicitly stated inclusion criteria. Interaction/reaction measurements shift the median skins for $^{48}$Ca, $^{50}$Ca, $^{124}$Sn and $^{132}$Sn from 0.137, 0.200, 0.137 and 0.187 fm to 0.169, 0.272, 0.176 and 0.252 fm. Adding CC gives 0.146, 0.233, 0.170 and 0.243 fm, illustrating that additional proton-sensitive constraints can steer neutron inference oppositely to the total absorption. With neutron-changing data the medians are 0.160, 0.251, 0.190 and 0.281 fm. The respective 95\% interval widths are reduced by approximately 15, 25, 35 and 31\% relative to charge radii alone. The quantitative gain remains conditional on the reaction response and adopted covariance. Excluding $^{132}$Sn gives a median $^{132}$Sn skin of 0.220 fm [0.074, 0.343], compared with 0.281 fm [0.150, 0.408] for all data; the reduced subset gives 0.264 fm [0.128, 0.391]. The most influential neutron-rich result is thus not robust against the data selection.

CREX gives $\skin(^{48}{\rm Ca})=0.121\pm0.026_{\rm exp}\pm0.024_{\rm model}$ fm~\cite{CREX2022}; dipole polarizability $2.07(22)$ fm$^3$ yields a model-dependent range of roughly 0.14--0.20 fm~\cite{Birkhan2017}. Our conditional Ca intervals overlap these independent constraints. For tin, the multi-probe analysis of Azizi \emph{et al.}~\cite{Azizi2026} reports latent skins of $0.1746(96)$ and $0.2326^{+0.0122}_{-0.0161}$ fm for $^{124}$Sn and $^{132}$Sn (68\% uncertainties). The fragmentation intervals encompass these estimates but are much broader. The probes are not interchangeable: parity-violating scattering probes a weak form factor, dipole polarizability the isovector dynamical response, and fragmentation an attenuation-weighted overlap. The common nuclear-structure assumptions and potentially overlapping hadronic inputs preclude simply multiplying their inferred skin distributions.

Most marginalized reaction coefficients retain nearly the full prior width (SM). The reference excitation energy and $\beta_E$ exhibit the largest relative reductions, but their original 95\% widths still span about 69 and 77\% of the explored ranges. Reweighting the $\beta_E$ posterior within its original support gives medians 2.94 (original), 2.19 (upper bound 3), 1.27 (upper bound 2), and 0.82 (truncated standard-normal prior). All corresponding 95\% intervals include zero. Therefore the preference for positive energy modulation does not determine its magnitude or establish an energy-dependent Pauli correction independent of the model.

The interpretation of the Fermi interpolation parameter
$\lambda_F$ requires particular care. Unlike the
microscopic Fermi momenta, which are determined by the
EDF densities, $\lambda_F$ controls the interpolation
between two prescriptions for evaluating the free NN
cross sections. Its posterior distribution therefore
quantifies the preference of the data for the adopted
averaging prescription within the present reaction
model, rather than constraining the intrinsic nucleon
momentum distribution itself. Correlations with Pauli
suppression and other attenuation corrections further
limit an independent physical interpretation of this
parameter.

The connection with the symmetry energy is not unique. In the droplet picture the skin depends on the separation of equivalent sharp neutron and proton surfaces and on their different widths. Both are affected by the bulk symmetry pressure $L=3\rho_{\rm sat}S'(\rho_{\rm sat})$, the surface stiffness, Coulomb effects, and shell occupation. Figure~\ref{fig:shape} directly illustrates the independent role of the surface. We do not report a new $J,L$ constraint: the inference has neither an audited mapping of all 50 EDFs to bulk and surface EOS parameters nor an independent joint likelihood for the other neutron-skin probes. Future simultaneous measurements at matched kinematics and multiple targets can vary the $pp/pn$ balance, geometric overlap, and electromagnetic excitation separately; paired charge radii, partial yields, and particle multiplicities are essential to distinguish these effects. 

\section{Conclusions}
Fragmentation cross sections, when combined with charge radii, can provide information not only on neutron-skin thickness but also on the spatial organization of the neutron-rich nuclear surface, potentially distinguishing surface displacement from increased diffuseness. However, rms radii alone do not determine the fragmentation cross sections. The distinction between interaction, reaction, charge-changing, and neutron-changing cross sections is essential and is often inadequately addressed.

Charge radii, interaction cross sections and partial fragmentation yields constrain distinct aspects of the nuclear surface and reaction dynamics. The fixed-density benchmarks quantify the compensation between NN range, medium suppression, Fermi averaging and trajectory corrections, and identify sensitivity to the choice of spatial survival average. Independently varying neutron size and diffuseness demonstrates that even a charge-preserving primary neutron-removal observable is not a unique neutron-skin measurement. The corrected excitation calculation redistributes an important but limited number of events. 

The broad calcium interaction trend and neon isotope dependence are reproduced, but the systematic calcium CC deficit and the large $^{132}$Sn neutron-only deficit identify physics that is not resolved by the present calibration. The screened-data sensitivity analysis indicates potential for complementary neutron-skin information, conditional on the adopted reaction and density parametrizations. Adding precise experimental data, validating the nonlinear density response, and recalibrating the corrected reaction model are prerequisites for a quantitative improvement of existing EOS constraints. 

These requirements motivate measurements of all channels at common beam energy and target, supplemented by inelastic and decay observables. The potentially unique advantage of fragmentation experiments is that they can be applied systematically to radioactive isotopes that are difficult to study using conventional stable-target experiments. Together with charge radii they can test and extend the multi-probe conclusions of Ref.~\cite{Azizi2026} into isotopic regions not accessible to stable-target probes, discriminate density-shape effects from reaction-model effects, and eventually establishing a more robust connection to the symmetry energy. Our present analysis is an intermediate physics benchmark, not a demonstration of a tighter EOS constraint.

\medskip

{\bf Acknowledgements}

C.A.B. and T.S.C.D. acknowledge support by the U.S. Department of Energy under Grant No. DE-SC0026074. C.A.B. acknowledges support by the ExtreMe Matter Institute EMMI at the GSI Helmholtzzentrum f\"ur Schwerionenforschung. R.V.L. was supported by INCT-FNA (Instituto Nacional de Ci\^encia e Tecnologia, F\'isica Nuclear e Aplica\c c\~oes), research project No. 464898/2014-5, and acknowledges support from CAPES/FAPERJ/CNPq. 

\medskip

{\bf Data availability}

There are no publicly available research data or software supporting this manuscript. Requests for further information or data should be sent to the authors.

%

\clearpage
\onecolumngrid

\setcounter{section}{0}
\setcounter{subsection}{0}
\setcounter{subsubsection}{0}
\setcounter{equation}{0}
\setcounter{figure}{0}
\setcounter{table}{0}
\renewcommand{\thesection}{S\arabic{section}}
\renewcommand{\thesubsection}{\thesection.\arabic{subsection}}
\renewcommand{\thesubsubsection}{\thesubsection.\arabic{subsubsection}}
\renewcommand{\theequation}{S\arabic{equation}}
\renewcommand{\thefigure}{S\arabic{figure}}
\renewcommand{\thetable}{S\arabic{table}}
\renewcommand{\theHsection}{supp.\arabic{section}}
\renewcommand{\theHsubsection}{\theHsection.\arabic{subsection}}
\renewcommand{\theHsubsubsection}{\theHsubsection.\arabic{subsubsection}}
\renewcommand{\theHequation}{supp.\arabic{equation}}
\renewcommand{\theHfigure}{supp.\arabic{figure}}
\renewcommand{\theHtable}{supp.\arabic{table}}

\begin{center}
{\Large\bfseries Supplemental Material\par}
\vspace{0.6em}
{\large\bfseries Nuclear densities and reaction dynamics in
high-energy fragmentation: complementary constraints on neutron skins\par}
\vspace{0.8em}
{Taslima S.C. Diba, Carlos A. Bertulani, and Ronaldo V. Lobato\par}
\end{center}
\vspace{0.5em}

\section{Charge-radius benchmark}
The 77 nuclei span 17 elements. Of 211 named EDFs, 188 have complete predictions; the evidence-based top 50
retain 96.05\% of the posterior mass. The effective number across the 188 discrete models is 7.40. The original
charge-only evidence order appears in Table S1. 

\begin{table}[htbp]
\caption{The 50 highest-ranked EDFs in the charge-radius benchmark of 77 nuclei, in the original evidence-based order. RMS denotes the charge-radius residual in fm. References to the interaction parametrizations are given after their names. The numerical precision is retained for reproducibility.\label{tab:top50}}
\centering
\small
\setlength{\tabcolsep}{4.2pt}
\begin{tabular}{rlr@{\hspace{2em}}rlr}
\toprule
Rank & EDF & RMS (fm) & Rank & EDF & RMS (fm) \\
\midrule
1 & SV-mas07~\cite{Klupfel2009} & 0.0631 & 26 & KDE0~\cite{Agrawal2005} & 0.0656 \\
2 & SkI4~\cite{ReinhardFlocard1995} & 0.0713 & 27 & SKRA~\cite{Rashdan2000} & 0.0608 \\
3 & SIV~\cite{Beiner1975} & 0.0597 & 28 & SLy9~\cite{Chabanat1995Thesis,Pan2021} & 0.0680 \\
4 & Skz4~\cite{Margueron2002} & 0.0624 & 29 & SkI5~\cite{ReinhardFlocard1995} & 0.0667 \\
5 & Skz3~\cite{Margueron2002} & 0.0626 & 30 & T7~\cite{Tondeur1984} & 0.0634 \\
6 & SGI~\cite{VanGiaiSagawa1981} & 0.0607 & 31 & Skz1~\cite{Margueron2002} & 0.0643 \\
7 & SGII~\cite{VanGiaiSagawa1981} & 0.0632 & 32 & SV-bas~\cite{Klupfel2009} & 0.0640 \\
8 & QMC~\cite{WangQiXu2011,Guichon2006} & 0.0614 & 33 & SkMP~\cite{Bennour1989} & 0.0615 \\
9 & SAMi~\cite{RocaMaza2012} & 0.0625 & 34 & SV-K241~\cite{Klupfel2009} & 0.0643 \\
10 & Skz2~\cite{Margueron2002} & 0.0630 & 35 & SV-K218~\cite{Klupfel2009} & 0.0637 \\
11 & SkD~\cite{Xu2014} & 0.0627 & 36 & SQMC700~\cite{Guichon2006} & 0.0650 \\
12 & SLy7~\cite{Chabanat1998} & 0.0613 & 37 & SLy0~\cite{Chabanat1995Thesis,Pan2021} & 0.0654 \\
13 & MSk5star~\cite{Farine2001} & 0.0616 & 38 & BSkG2~\cite{Ryssens2022} & 0.0624 \\
14 & SkI3~\cite{ReinhardFlocard1995} & 0.0667 & 39 & T8~\cite{Tondeur1984} & 0.0636 \\
15 & Zhang20\_No9~\cite{Zhang2020} & 0.0627 & 40 & Skchimstar~\cite{Zhang2018Skchi} & 0.0663 \\
16 & SLy6~\cite{Chabanat1998} & 0.0622 & 41 & SV-kap02~\cite{Klupfel2009} & 0.0642 \\
17 & SV-mas08~\cite{Klupfel2009} & 0.0633 & 42 & SIII~\cite{Beiner1975} & 0.0628 \\
18 & Skb~\cite{Kohler1976} & 0.0669 & 43 & SLy230a~\cite{Chabanat1997} & 0.0670 \\
19 & RATP~\cite{Rayet1982,Dutra2012} & 0.0673 & 44 & SkC~\cite{Xu2014} & 0.0768 \\
20 & SLy10~\cite{Chabanat1998} & 0.0613 & 45 & SkM~\cite{Krivine1980} & 0.0632 \\
21 & Zhang20\_No11~\cite{Zhang2020} & 0.0648 & 46 & SkA267~\cite{Malik2019} & 0.0678 \\
22 & SV-sym28~\cite{Klupfel2009} & 0.0638 & 47 & Zhang20\_No13~\cite{Zhang2020} & 0.0648 \\
23 & Ska~\cite{Kohler1976} & 0.0642 & 48 & BSk6~\cite{Goriely2003} & 0.0622 \\
24 & SkO~\cite{Reinhard1999} & 0.0692 & 49 & Zhang20\_No7~\cite{Zhang2020} & 0.0648 \\
25 & SLy2~\cite{Chabanat1995Thesis,Pan2021} & 0.0645 & 50 & SLy8~\cite{Chabanat1995Thesis,Pan2021} & 0.0654 \\
\bottomrule
\end{tabular}
\end{table}

\section{Reaction cross section input}

The original reaction calibration used 50 experimental observations at 44 distinct
projectile-target-energy combinations: 17 interaction, 19 reaction,
11 charge-changing, and three neutron-changing cross sections.  The
intended beam-energy criterion was $E_{\rm lab}/A_P>100$ MeV.

We distinguish $\sigma_I$, the cross section for a change in projectile
identity $(A_P,Z_P)$, from $\sigma_R$, the total nonelastic reaction cross
section, which may additionally include excitation without a change in
projectile identity, including target-only excitation. We denote by
$\sigma_{CC}$ the measured charge-changing channel and by $\sigma_{\Delta N}$
the neutron-changing channel with projectile charge retained, as intended
in the model. The model treats charge loss, not arbitrary charge pickup.
The measured charge-changing and neutron-removal event definitions must
be checked source by source; neither subtraction of total and charge-changing
cross sections nor the agreement of their sum with $\sigma_R$ proves that
the measurements are independent. 

\begin{longtable}{@{}rllrrrlc@{}}
\caption{List of 50 observations (44 distinct kinematics)
used in the calibration. Cross sections and errors are in mb;
where available, statistical and systematic components are
listed in parentheses. The target column shows catalogue
target / calculation target when they differ. Energies are
in MeV/nucleon. }
\label{tab:dataaudit}\\
\toprule
ID & Projectile & Target & $E$ & Type & $\sigma$ &
$u$ (stat, syst) & Reference\\
\midrule
\endfirsthead
\toprule
ID & Projectile & Target & $E$ & Type & $\sigma$ &
$u$ (stat, syst) & Reference\\
\midrule
\endhead
\midrule
\multicolumn{8}{r}{Continued on next page}\\
\endfoot
\bottomrule
\endlastfoot
1 & ${}^{12}\mathrm{C}$ & ${}^{12}\mathrm{C}$ & 118.4 & $R$ & 919 & 11 & \cite{Takechi2009,Takechi2012} \\
2 & ${}^{12}\mathrm{C}$ & ${}^{12}\mathrm{C}$ & 121.1 & $R$ & 910 & 6 & \cite{Takechi2009,Takechi2012} \\
3 & ${}^{12}\mathrm{C}$ & ${}^{12}\mathrm{C}$ & 139.8 & $R$ & 870 & 5 & \cite{Takechi2009,Takechi2012} \\
4 & ${}^{12}\mathrm{C}$ & ${}^{12}\mathrm{C}$ & 157.4 & $R$ & 831 & 9 & \cite{Takechi2009,Takechi2012} \\
5 & ${}^{12}\mathrm{C}$ & ${}^{12}\mathrm{C}$ & 195.5 & $R$ & 797 & 13 & \cite{Takechi2009,Takechi2012} \\
6 & ${}^{12}\mathrm{C}$ & ${}^{12}\mathrm{C}$ & 200 & $R$ & 864 & 45 & \cite{Kox1987} \\
7 & ${}^{12}\mathrm{C}$ & ${}^{12}\mathrm{C}$ & 224.5 & $R$ & 789 & 12 & \cite{Takechi2009,Takechi2012} \\
8 & ${}^{12}\mathrm{C}$ & ${}^{12}\mathrm{C}$ & 250 & $R$ & 873 & 60 & \cite{Kox1987} \\
9 & ${}^{12}\mathrm{C}$ & ${}^{12}\mathrm{C}$ & 250.8 & $R$ & 782 & 10 & \cite{Takechi2009,Takechi2012} \\
10 & ${}^{12}\mathrm{C}$ & ${}^{12}\mathrm{C}$ & 274.7 & $R$ & 776 & 12 & \cite{Takechi2009,Takechi2012} \\
11 & ${}^{12}\mathrm{C}$ & ${}^{12}\mathrm{C}$ & 300 & $R$ & 858 & 60 & \cite{Kox1987} \\
12 & ${}^{12}\mathrm{C}$ & ${}^{12}\mathrm{C}$ & 324.9 & $R$ & 773 & 11 & \cite{Takechi2009,Takechi2012} \\
13 & ${}^{12}\mathrm{C}$ & ${}^{12}\mathrm{C}$ & 372.4 & $R$ & 770 & 14 & \cite{Takechi2009,Takechi2012} \\
14 & ${}^{12}\mathrm{C}$ & ${}^{12}\mathrm{C}$ & 400& $I$ & 758.6 & 2.6 & \cite{Ponnath2024} \\
15 & ${}^{12}\mathrm{C}$ & ${}^{12}\mathrm{C}$ & 550& $I$ & 797.0 & 2.7 & \cite{Ponnath2024} \\
16 & ${}^{12}\mathrm{C}$ & ${}^{12}\mathrm{C}$ & 650& $I$ & 815.0 & 2.6 & \cite{Ponnath2024} \\
17 & ${}^{12}\mathrm{C}$ & ${}^{12}\mathrm{C}$ & 800& $I$ & 834.6 & 3.3 & \cite{Ponnath2024} \\
18 & ${}^{12}\mathrm{C}$ & ${}^{12}\mathrm{C}$ & 1000 & $I$ & 838.1 & 2.5 & \cite{Ponnath2024} \\
19 & ${}^{12}\mathrm{C}$ & ${}^{\rm nat}\mathrm{Fe}$ / ${}^{56}\mathrm{Fe}$ & 200 & $R$ & 1648 & 110 & \cite{Kox1987} \\
20 & ${}^{12}\mathrm{C}$ & ${}^{\rm nat}\mathrm{Fe}$ / ${}^{56}\mathrm{Fe}$ & 250 & $R$ & 1595 & 120 & \cite{Kox1987} \\
21 & ${}^{12}\mathrm{C}$ & ${}^{\rm nat}\mathrm{Fe}$ / ${}^{56}\mathrm{Fe}$ & 300 & $R$ & 1575 & 110 & \cite{Kox1987} \\
22 & ${}^{44}\mathrm{Ca}$ & ${}^{12}\mathrm{C}$ & 270 & $CC$ & 1351 & 14.142 (10,10) & \cite{Tanaka2022} \\
23 & ${}^{44}\mathrm{Ca}$ & ${}^{12}\mathrm{C}$ & 280 & $I$ & 1503 & 13.416 (12,6) & \cite{Tanaka2020} \\
24 & ${}^{46}\mathrm{Ca}$ & ${}^{12}\mathrm{C}$ & 280 & $I$ & 1505 & 10.817 (9,6) & \cite{Tanaka2020} \\
25 & ${}^{46}\mathrm{Ca}$ & ${}^{12}\mathrm{C}$ & 290 & $CC$ & 1300 & 17 (8,15) & \cite{Tanaka2022} \\
26 & ${}^{48}\mathrm{Ca}$ & ${}^{12}\mathrm{C}$ & 280 & $I$ & 1498 & 18.028 (17,6) & \cite{Tanaka2020} \\
27 & ${}^{48}\mathrm{Ca}$ & ${}^{12}\mathrm{C}$ & 300 & $CC$ & 1259 & 21.26 (14,16) & \cite{Tanaka2022} \\
28 & ${}^{50}\mathrm{Ca}$ & ${}^{12}\mathrm{C}$ & 280 & $I$ & 1615 & 14.318 (13,6) & \cite{Tanaka2020} \\
29 & ${}^{50}\mathrm{Ca}$ & ${}^{12}\mathrm{C}$ & 283 & $CC$ & 1297 & 25.495 (11,23) & \cite{Tanaka2022} \\
30 & ${}^{72}\mathrm{Kr}$ & ${}^{12}\mathrm{C}$ & 1050 & $I$ & 2195 & 138 & \cite{Yamaguchi2008} \\
31 & ${}^{76}\mathrm{Kr}$ & ${}^{12}\mathrm{C}$ & 1050 & $I$ & 2002 & 19 & \cite{Yamaguchi2008} \\
32 & ${}^{80}\mathrm{Kr}$ & ${}^{12}\mathrm{C}$ & 1050 & $I$ & 2034 & 21 & \cite{Yamaguchi2008} \\
33 & ${}^{22}\mathrm{Mg}$ & ${}^{12}\mathrm{C}$ & 120 & $CC$ & 1152 & 6 & \cite{Ishitani2024} \\
34 & ${}^{22}\mathrm{Mg}$ & ${}^{1}\mathrm{H}$ & 120 & $CC$ & 325 & 5 & \cite{Ishitani2024} \\
35 & ${}^{20}\mathrm{Ne}$ & ${}^{12}\mathrm{C}$ & 240 & $I$ & 1045 & 10 & \cite{Takechi2010} \\
36 & ${}^{22}\mathrm{Ne}$ & ${}^{12}\mathrm{C}$ & 120 & $CC$ & 1017 & 9 & \cite{Ishitani2024} \\
37 & ${}^{22}\mathrm{Ne}$ & ${}^{12}\mathrm{C}$ & 240 & $I$ & 1095 & 10 & \cite{Takechi2010} \\
38 & ${}^{22}\mathrm{Ne}$ & ${}^{1}\mathrm{H}$ & 120 & $CC$ & 272 & 9 & \cite{Ishitani2024} \\
39 & ${}^{24}\mathrm{Ne}$ & ${}^{12}\mathrm{C}$ & 240 & $I$ & 1170 & 10 & \cite{Takechi2010} \\
40 & ${}^{26}\mathrm{Ne}$ & ${}^{12}\mathrm{C}$ & 240 & $I$ & 1240 & 20 & \cite{Takechi2010} \\
41 & ${}^{28}\mathrm{Ne}$ & ${}^{12}\mathrm{C}$ & 240 & $I$ & 1290 & 20 & \cite{Takechi2010} \\
42 & ${}^{124}\mathrm{Sn}$ & ${}^{12}\mathrm{C}$ & 501 & $\Delta N$ & 532 & 45 & \cite{Schindler2017} \\
43 & ${}^{124}\mathrm{Sn}$ & ${}^{12}\mathrm{C}$ & 501 & $R$ & 2602 & 41 & \cite{Schindler2017} \\
44 & ${}^{124}\mathrm{Sn}$ & ${}^{12}\mathrm{C}$ & 501 & $CC$ & 2062 & 53 & \cite{Schindler2017} \\
45 & ${}^{128}\mathrm{Sn}$ & ${}^{12}\mathrm{C}$ & 550 & $\Delta N$ & 289 & 277 & \cite{Schindler2017} \\
46 & ${}^{128}\mathrm{Sn}$ & ${}^{12}\mathrm{C}$ & 550 & $R$ & 2703 & 292 & \cite{Schindler2017} \\
47 & ${}^{128}\mathrm{Sn}$ & ${}^{12}\mathrm{C}$ & 550 & $CC$ & 2415 & 476 & \cite{Schindler2017} \\
48 & ${}^{132}\mathrm{Sn}$ & ${}^{12}\mathrm{C}$ & 443 & $\Delta N$ & 857 & 85 & \cite{Schindler2017} \\
49 & ${}^{132}\mathrm{Sn}$ & ${}^{12}\mathrm{C}$ & 443 & $R$ & 2952 & 87 & \cite{Schindler2017} \\
50 & ${}^{132}\mathrm{Sn}$ & ${}^{12}\mathrm{C}$ & 443 & $CC$ & 2086 & 95 & \cite{Schindler2017} \\
\end{longtable}

\section{Reaction prescriptions and implementation checks}
\subsection{Free nucleon-nucleon cross sections and medium correction}
The free NN fits used for the independent calculations follow the archived source parametrization \cite{BertulaniDeConti2010}. We freeze the fits outside 10--5000 MeV and convert mb to fm$^2$ by dividing by 10. Charge symmetry gives $\sigma_{nn}=\sigma_{pp}$. With $\rho_P$ and $\rho_T$ the total midpoint densities, $\rho_0=0.17$ fm$^{-3}$, $u=(\rho_P+\rho_T)/\rho_0$, and $d=|\rho_P-\rho_T|/(\rho_P+\rho_T)$, the implemented blocking factor, with $E$ given in MeV, is  \cite{BertulaniDeConti2010}
\begin{equation}
 S_0=\frac{1}{1+1.892[2\min(\rho_P,\rho_T)/\rho_0]d^{2.75}}
 \begin{cases}
 1-37.02u^{2/3}/E,&E>46.27u^{2/3},\\
 E/(231.38u^{2/3}),&\text{otherwise}.
 \end{cases}
\end{equation}
The factor is restricted to the interval [0,1]. To account for uncertainties in the strength of the
Pauli-blocking correction adopted in
Ref.~\cite{BertulaniDeConti2010}, we introduce a
modified suppression factor
$S_P=1-\alpha_P(1-S_0)$, where $S_0$ is the original
Pauli-blocking factor and $\alpha_P$ controls the
strength of the correction. The limits $\alpha_P=0$ and $\alpha_P=1$ correspond
to the free-space NN cross sections and the original
Pauli-blocking prescription, respectively.

\subsection{Higher-order eikonal and excitation corrections}
For an absorptive nucleon-nucleus potential $\mathcal U_q=-iW_q$, we define $W_{3q}=\int_{-\infty}^{\infty}W_q^3(\sqrt{b^2+z^2})\dif z$. The higher-order prescription of Wallace type \cite{Wallace1971,Wallace1973,Teixeira2022} is
\begin{equation}
 \Delta\chi_q=-\frac{k}{2(2E)^3}
 \left(W_{3q}+\frac{5}{3}bW_{3q}'+\frac{1}{3}b^2W_{3q}''\right)
 +\frac{b}{24k^2}\left(\chi_q^{(0)\prime}\right)^3 .
\end{equation}
Here $k=\sqrt{2m_u c^2E}/(\hbar c)$ in the implemented nonrelativistic expansion, and $\chi_q=\chi_q^{(0)}+\lambda_e\Delta\chi_q$ with physical bounds on the resulting survival probability. 

We use a ``sudden"  model  for the nuclear quadrupole excitation  with  the projected potential $\int W_q\dif z=\hbar v\chi_q^{(0)}$ and thus the squared dimensionless excitation amplitude
\begin{equation}
 q_Q=\left[\kappa_Q\delta_2(Z_P\chi_p^{(0)\prime}+N_P\chi_n^{(0)\prime})\right]^2. \label{qqE2}
\end{equation}
This prescription is motivated by the Bohr--Mottelson
model of collective surface vibrations
\cite{BohrMottelson1975}, in which the quadrupole
transition potential is proportional to
$\delta_2\,dU/dR$. Indeed, for a local absorptive
potential $U_q=-iW_q$,
\begin{equation}
 \frac{d\chi_q^{(0)}}{db}=
 \frac{1}{\hbar v}\int_{-\infty}^{\infty}
 \dif z\,\frac{b}{R}\frac{\dif W_q(R)}{\dif R},
\end{equation}
where $R=\sqrt{b^2+z^2}$. Thus,
Eq.~(\ref{qqE2}) retains the characteristic
surface-gradient dependence of the vibrational
deformation potential, within a simplified sudden
approximation.

\subsection{Coulomb deflection}

The straight-line trajectory assumed in the eikonal approximation
neglects the repulsive Coulomb interaction between the projectile
and target nuclei. Although this approximation becomes increasingly
accurate at high bombarding energies, Coulomb repulsion increases
the distance of closest approach, thereby reducing the overlap of
the nuclear densities and, consequently, the probability of nucleon
removal.

For a classical Rutherford trajectory, conservation of energy and
angular momentum yields the distance of closest approach
$
    b_C = a_C + \sqrt{a_C^2+b^2},
$
where $b$ is the asymptotic impact parameter. In the present
implementation, we adopt
$
    a_C =
    \lambda_C {Z_P Z_T e^2}/(2\gamma E_{\rm cm}^{\rm app}),
$
with
$
    E_{\rm cm}^{\rm app} =
    E A_P A_T/(A_P+A_T),
$
where $E$ is the projectile kinetic energy per nucleon,
$A_P$ ($A_T$) and $Z_P$ ($Z_T$) are the projectile (target)
mass and charge numbers, respectively, and $\gamma$ is the
Lorentz factor. The factor $\gamma$ provides an approximate
relativistic modification of the Coulomb trajectory prescription,
rather than an exact relativistic two-body trajectory calculation.

The dimensionless coefficient $\lambda_C$ allows for uncertainties
associated with this approximate treatment of the collision
trajectory. The limit $\lambda_C=0$ recovers the straight-line
approximation, whereas $\lambda_C=1$ corresponds to the nominal
Coulomb-deflection prescription.

The correction is implemented by evaluating the nuclear
attenuation and the corresponding nucleon survival probabilities
at the effective impact parameter $b_C$,
\begin{equation}
    p_q(b)=\exp\left[-2\chi_q(b_C)\right].
\end{equation}
For example, the total primary abrasion cross section becomes
\begin{equation}
    \sigma_{\rm abr}
    =2\pi\int_0^\infty b\,db
    \left[1-p_p^Z(b_C)p_n^N(b_C)\right],
\end{equation}
where the integration measure remains defined in terms of the
asymptotic impact parameter $b$.

For $a_C/b\ll 1$, 
$
    b_C \simeq b+a_C+{a_C^2}/{2b},
$
illustrating that Coulomb repulsion effectively displaces the
collision trajectory toward larger distances. The correction
becomes increasingly important for large projectile and target
charges and at lower collision energies, while gradually
vanishing in the high-energy limit.

This prescription accounts approximately for the geometric
consequences of Coulomb repulsion without explicitly integrating
the curved trajectory. It is distinct from Coulomb excitation,
which transfers energy to the internal degrees of freedom of the
projectile and may subsequently induce particle emission.

\subsection{Coulomb excitation}

The electric dipole response of a moving projectile in the target electromagnetic field is described in the equivalent-photon approximation~\cite{BertulaniBaur1988}. For the current cascade the resonance is concentrated at
$
 E_D=31.2 A_P^{-1/3}+20.6 A_P^{-1/6}\ \mathrm{MeV}.
$
The E1 Thomas-Reiche-Kuhn photoabsorption sum is parametrized as
\begin{equation}
 S_{E1}=f_{E1}\,60\frac{N_PZ_P}{A_P}\ \mathrm{MeV\,mb}.
\end{equation}
The fitted dimensionless $f_{E1}$ scales the nominal integrated strength, without changing its centroid. In the local virtual-photon calculation, for $\xi=E_D b/(\gamma\hbar v)$, $\beta=v/c$ and $\gamma =(1-\beta^2)^{-1}$,
\begin{align}
 n_{E1}(b)&=\frac{Z_T^2\alpha_{\rm em}}{\pi^2\beta^2 b^2}\xi^2
 [K_1^2(\xi)+\gamma^{-2}K_0^2(\xi)],\\
 q_C(b)&=\frac{S_{E1}/10}{E_D} n_{E1}(b).
 \label{eq:cex}
\end{align}
The factor 10 converts mb to fm$^2$. $K_\nu$ denotes a modified Bessel function and $\alpha_{\rm em}\simeq1/137.036$. The scale rises as $Z_T^2$ at a fixed trajectory and is particularly relevant to heavy targets; for carbon targets its main effect on neutron removal is often modest. The sharp-cutoff equivalent photon integral uses the minimum impact parameter
\begin{align}
 b_0=1.34\left[A_P^{1/3}+A_T^{1/3}
 -0.75(A_P^{-1/3}+A_T^{-1/3})\right]\,\fm .
\end{align}

For independent harmonic modes with Poisson means $q_Q,q_C$, the intact-projectile inelastic contribution is
\begin{equation}
 \sigma_{\rm exc}=2\pi\int b\dif b\,
 p_p^Zp_n^N[1-e^{-q_Q-q_C}],
 \label{supp:eq:exc}
\end{equation}
evaluated with the Coulomb-deflected trajectory. This avoids counting a direct abrasion event as a second distinct reaction. Retained phonon probabilities $e^{-q}q^j/j!$ feed the decay cascade with the appropriate excitation energies. 

\subsection{Abrasion-ablation and excitation energy}

In the abrasion-ablation picture~\cite{Carlson1995},
the collision proceeds through two successive stages.
During the abrasion stage, nucleons are removed from
the projectile, leaving an excited prefragment.
During the subsequent ablation stage, this prefragment
de-excites through particle evaporation and electromagnetic
decay. In particular, an abrasion event involving only
neutron removal can ultimately contribute to the
charge-changing cross section if the excited prefragment
subsequently emits charged particles.

Let $A_P=N_P+Z_P$ denote the projectile mass number,
with $N_P$ and $Z_P$ being its neutron and proton numbers,
respectively. The removal of $x$ neutrons produces
a prefragment with mass number $A_P-x$ and charge $Z_P$.
The mean excitation energy of this prefragment is
parametrized as
\begin{align}
 \bar E_x^*&=x\epsilon(A_P,I_P),\\
 \epsilon(A,I)&=\epsilon_0+\epsilon_A A^{-1/3}
 +\epsilon_I I \nonumber\\
 &=\epsilon_{48,0.15}
 +\epsilon_A(A^{-1/3}-48^{-1/3})
 +\epsilon_I(I-0.15),
 \label{supp:eq:eps}
\end{align}
where $I=(N-Z)/A$ is the neutron-proton asymmetry,
and $I_P=(N_P-Z_P)/A_P$ is its value for the
projectile. The quantity $\epsilon(A,I)$ represents
the mean excitation energy deposited per abraded
neutron, and $\epsilon_0$, $\epsilon_A$, and
$\epsilon_I$ are phenomenological coefficients with
dimensions of energy.

The term proportional to $A^{-1/3}$ accounts for
a possible dependence of the deposited excitation
energy on the surface-to-volume ratio of the nucleus,
whereas the term proportional to $I$ allows for
a dependence on its neutron-proton asymmetry.
These terms provide a phenomenological description
of the variations in excitation energy associated
with differences in nuclear size, shell structure,
and neutron and proton separation energies.

For the numerical analysis, the excitation-energy
parametrization is expressed relative to a reference
nucleus characterized by $A=48$ and $I=0.15$.
The corresponding excitation-energy coefficient is
\begin{equation}
 \epsilon_{48,0.15}
 =\epsilon_0+\epsilon_A48^{-1/3}+0.15\epsilon_I.
\end{equation}
This centered parametrization is mathematically
equivalent to the original expression and is introduced
to reduce correlations among the inferred coefficients.

At each step of the statistical decay cascade, an
excited nucleus with mass number $A'$, proton number
$Z'$, neutron number $N'=A'-Z'$, and excitation energy
$U$ can emit a particle of type $j$, characterized by
mass number $a_j$, charge number $z_j$, and intrinsic
spin $s_j$. The daughter nucleus has mass and charge
numbers $A'-a_j$ and $Z'-z_j$, respectively.
The separation energy for emission channel $j$ is
calculated from the AME2020 atomic mass evaluation
\cite{WangAME2020}.

Within the Weisskopf--Ewing statistical evaporation
formalism~\cite{Weisskopf1937,WeisskopfEwing1940,Furihata2000},
the principle of detailed balance relates the probability
of particle emission to that of the inverse absorption
reaction. The differential decay width for particle
emission is given by
\begin{equation}
 \frac{\dif\Gamma_j}{\dif t}=
 \frac{g_j\mu_j}{\pi^2\hbar^2}\,
 t\sigma^{\rm inv}_j(t)
 \frac{\rho_{A'-a_j,Z'-z_j}(U-S_j-t)}
 {\rho_{A',Z'}(U)} .
 \label{eq:weiss}
\end{equation}
where $\Gamma_j$ is the partial decay width,
$t$ is the relative kinetic energy of the emitted
particle and the daughter nucleus, and
$g_j=2s_j+1$ is the spin degeneracy of the emitted
particle. The quantity $\mu_j$ is the reduced mass
of the particle-daughter system.
The quantity $\sigma^{\rm inv}_j(t)$ is the inverse
reaction cross section for absorption of particle $j$
by the daughter nucleus at relative energy $t$.
The functions $\rho_{A',Z'}(U)$ and
$\rho_{A'-a_j,Z'-z_j}(U-S_j-t)$ denote the nuclear
level densities of the parent and daughter nuclei
at their respective excitation energies.

The ratio of level densities in Eq.~(\ref{eq:weiss})
reflects the statistical weight of the available
final states relative to that of the initial state.
The total partial width is obtained by integrating
over the energetically accessible interval.
The probability of decay through a given channel
is determined by its partial width relative to
the sum of all competing widths,
\begin{equation}
 P_j(U)=\frac{\Gamma_j(U)}
 {\Gamma_\gamma(U)+\sum_k\Gamma_k(U)},
 \label{eq:branching}
\end{equation}
where $\Gamma_\gamma$ denotes the electromagnetic
decay width and the sum extends over all energetically
accessible particle-emission channels.

Following particle emission, the excitation energy
of the daughter nucleus becomes
$
 U_{\rm daughter}=U-S_j-t.
$
The decay sequence is repeated until no further
particle emission is energetically possible, with
electromagnetic emission providing a competing
mechanism for the removal of the remaining excitation
energy.

Rather than employing a sharp Coulomb threshold,
we approximate the inverse reaction cross section
for charged-particle emission using the Wong
formula~\cite{Wong1973}, derived from the
Hill-Wheeler transmission probability for a
parabolic potential barrier~\cite{HillWheeler1953},
\begin{equation}
 t\sigma^{\rm inv}_j(t)=
 \frac{R_j^2\hbar\omega}{2}
 \ln\left[
 1+\exp\left(\frac{2\pi(t-B_j)}{\hbar\omega}\right)
 \right],
 \label{eq:barrier}
\end{equation}
where $t$ is the relative kinetic energy of the
emitted particle and daughter nucleus, $R_j$ is
the effective barrier radius, and $B_j$ is the
Coulomb barrier height. The quantity $\hbar\omega$
characterizes the curvature of the effective
interaction potential $V_j(r)$ at the barrier,
\begin{equation}
 \hbar\omega=
 \hbar\sqrt{-\frac{1}{\mu_j}
 \left.\frac{\dif^2 V_j(r)}{\dif r^2}
 \right|_{r=R_j}},
\end{equation}
where $\mu_j$ is the reduced mass of the
particle-daughter system.

In the present implementation, $R_j$ is approximated
by the geometrical interaction radius, and
$\hbar\omega$ is treated as a phenomenological
parameter. At energies well above the Coulomb barrier,
Eq.~(\ref{eq:barrier}) approaches the classical
expression
$
 \sigma^{\rm inv}_j(t)\simeq
 \pi R_j^2\left(1-{B_j}/{t}\right).
$
For neutron emission, the Coulomb barrier is absent
and we adopt the simpler geometrical approximation
$
 \sigma^{\rm inv}_j(t)=\pi R_j^2.
$

For charged-particle emission, the inverse cross
section must account for the Coulomb repulsion
between the emitted particle and the daughter
nucleus. The corresponding Coulomb barrier is
approximated by
$
 B_j={e^2z_j(Z'-z_j)}/{R_j}
$.
The parameter $\hbar\omega$ controls
the energy interval over which the transition from
subbarrier penetration to classical emission occurs.

At sufficiently low energies, however, the parabolic
barrier approximation does not adequately represent
the long-range Coulomb potential. Therefore, for
$t<B_j$, the expression in Eq.~(\ref{eq:barrier})
is multiplied by the additional correction factor
\begin{equation}
 F_j(t)=
 \exp\left[
 \min\left(
 0,\frac{2\pi(B_j-t)}{\hbar\omega}
 -\mathcal A_j
 \right)
 \right],
 \label{eq:subbarrier}
\end{equation}
where $\mathcal A_j$ is the dimensionless
semiclassical Coulomb tunneling action,
\begin{equation}
 \mathcal A_j=
 \frac{2\sqrt{2\mu_jt}}{\hbar}
 \frac{e^2z_j(Z'-z_j)}{t}
\left[
 \arccos\sqrt{\frac{t}{B_j}}
 -\sqrt{\frac{t}{B_j}
 \left(1-\frac{t}{B_j}\right)}
 \right].
 \label{eq:coulombaction}
\end{equation}
This expression corresponds to the WKB action
evaluated between the nuclear interaction radius
$R_j$ and the outer Coulomb turning point
$
 r_{\rm out}={e^2z_j(Z'-z_j)}/{t},
$ including a factor of two.
The correction factor in Eq.~(\ref{eq:subbarrier})
is bounded by unity and suppresses the subbarrier
emission probability whenever the Coulomb tunneling
action exceeds that associated with the parabolic
barrier approximation. This prescription is particularly
important for the competition between neutron and
charged-particle evaporation, and consequently for
the calculated charge-changing cross sections.

The nuclear level density is described by a regularized
back-shifted Fermi-gas expression,
\begin{align}
 \rho(U)&=
 \frac{\exp(2\sqrt{a_{\rm ld}u})}
 {12\sqrt{2}\,a_{\rm ld}^{1/4}
 (u+1\MeV)^{5/4}},\\
 u&=\max(U-\Delta_{\rm pair},0),
 \label{eq:effectiveexcitation}\\
 a_{\rm ld}&=\frac{A'}{k_{\rm ld}}
 \max\left[
 0.2,1+f_{\rm sh}\delta W
 \frac{1-e^{-\gamma_{\rm sh}u}}{u}
 \right].
 \label{eq:ld}
\end{align}
Here, $\rho(U)$ is the density of nuclear levels
per unit excitation energy, $u$ is the effective
excitation energy after accounting for pairing,
and $a_{\rm ld}$ is the nuclear level-density
parameter, expressed in MeV$^{-1}$.
The coefficient $k_{\rm ld}$, expressed in MeV,
determines the asymptotic magnitude of the
level-density parameter,
$
 a_{\rm ld}\longrightarrow {A'}/{k_{\rm ld}}
$
at sufficiently high excitation energies. $f_{\rm sh}$ regulates the shell strength and \(\gamma_{\rm sh}\) regulates its energy dependence.

Within the statistical description of electromagnetic decay,
the gamma-emission kernel enters the differential decay width
through the ratio of the final and initial nuclear level
densities,
\begin{equation}
    \frac{d\Gamma_\gamma(U)}{dE_\gamma}
    =
    K_\gamma(E_\gamma)
    \frac{\rho_{A',Z'}(U-E_\gamma)}
         {\rho_{A',Z'}(U)}.
    \label{eq:gamma_differential_width}
\end{equation}
Unlike particle evaporation, electromagnetic decay preserves
the mass and charge numbers of the decaying nucleus. The
level-density ratio accounts for the statistical weight of
the available final nuclear states relative to that of the
initial state.

The kernel $K_\gamma$ is related to the electric dipole
transmission coefficient through
\begin{equation}
    K_\gamma(E_\gamma)
    = \frac{f_\gamma}{2\pi}T_{E1}(E_\gamma),
\end{equation}
where
\begin{equation}
    T_{E1}(E_\gamma)
    = 2\pi E_\gamma^3 s_{E1}(E_\gamma),
\end{equation}
and $s_{E1}$ is the gamma-ray strength function. The latter
is related to the photoabsorption cross section by
\begin{equation}
    s_{E1}(E_\gamma)
    =
    \frac{\sigma_{\rm abs}(E_\gamma)}
         {3\pi^2(\hbar c)^2 E_\gamma}.
\end{equation}
Adopting a Lorentzian parametrization of the giant dipole
resonance leads to the gamma-emission kernel given above.

The total electromagnetic decay width is obtained by
integrating over the energetically accessible photon energies,
\begin{equation}
    \Gamma_\gamma(U)
    =
    \int_0^U dE_\gamma\,
    K_\gamma(E_\gamma)
    \frac{\rho_{A',Z'}(U-E_\gamma)}
         {\rho_{A',Z'}(U)}.
\end{equation}
The probability of gamma emission relative to the competing
particle-emission channels is therefore
\begin{equation}
    P_\gamma(U)
    =
    \frac{\Gamma_\gamma(U)}
         {\Gamma_\gamma(U)+\sum_j\Gamma_j(U)}.
\end{equation}
Following gamma emission, the excitation energy is reduced
to $U'=U-E_\gamma$, and the statistical decay cascade
continues. This prescription neglects the explicit dependence
on nuclear spin and parity, consistently with the
Weisskopf--Ewing approximation adopted for particle evaporation.

Gamma emission can thus reduce the excitation energy below
the threshold for subsequent charged-particle emission,
modifying the competition between charge-changing and
charge-preserving neutron-removal channels.

The pairing backshift $\Delta_{\rm pair}$ is
approximated by
\begin{equation}
 \Delta_{\rm pair}=
 \begin{cases}
 +12/\sqrt{A'}~\mathrm{MeV},
       & \text{even-even nuclei},\\
 -12/\sqrt{A'}~\mathrm{MeV},
       & \text{odd-odd nuclei},\\
 0,    & \text{odd-mass nuclei}.
 \end{cases}
 \label{eq:pairing}
\end{equation}
This prescription approximately accounts for the
additional energy required to break nucleon pairs
in even-even nuclei and for the corresponding
odd-even differences in the available level densities.

Shell effects are introduced through the energy-dependent
level-density parameter in Eq.~(\ref{eq:ld}).
The quantity $\delta W$ is defined as the difference
between the experimental AME2020 mass energy and
a smooth liquid-drop mass estimate, calculated
using consistent mass conventions. It provides
a phenomenological proxy for shell effects rather
than a microscopic shell correction obtained from
a single-particle spectrum.

The dimensionless coefficient $f_{\rm sh}$ regulates
the magnitude of the shell contribution,  determines
the excitation-energy dependence of its damping.
The default values adopted in the present calculations
are
$
 f_{\rm sh}=1,$  $ \gamma_{\rm sh}=0.05~\mathrm{MeV}^{-1}.
$
At vanishing effective excitation energy, the
apparently singular term in Eq.~(\ref{eq:ld}) is
evaluated using its analytical limit,
$
 \lim_{u\rightarrow0}
 (1-e^{-\gamma_{\rm sh}u})/u
 =\gamma_{\rm sh}.
$
The lower bound of $0.2$ imposed on the shell
modification factor prevents unphysical negative
or vanishing values of the level-density parameter.

Electromagnetic decay competes with particle
evaporation throughout the statistical cascade.
The dominant contribution is approximated by
statistical electric dipole ($E1$) radiation,
with an energy dependence governed by the
giant dipole resonance of the decaying nucleus.
The adopted gamma-emission kernel is
\begin{equation}
 K_\gamma(E_\gamma)=
 \frac{f_\gamma\sigma_0\Gamma_D^2 E_\gamma^4}
 {3\pi^2(\hbar c)^2
 [(E_\gamma^2-E_{\rm G}^2)^2+
 E_\gamma^2\Gamma_D^2]} ,
 \label{eq:gammawidth}
\end{equation}
where $E_\gamma$ is the emitted photon energy,
$E_{\rm G}$ is the centroid energy of the giant
dipole resonance, $\Gamma_D$ is its width, and
$\sigma_0$ is the peak photoabsorption cross
section. The dimensionless coefficient $f_\gamma$
allows for phenomenological modifications of the
electromagnetic decay strength.

The giant dipole resonance centroid is parametrized
as
$
 E_{\rm G}=80 A'^{-1/3}~\mathrm{MeV},
$
and its width is fixed at
$
 \Gamma_D=5~\mathrm{MeV}.
$
The peak cross section is normalized using the
Thomas-Reiche-Kuhn electric dipole sum rule,
\begin{equation}
 \sigma_0=
 \frac{2}{\pi\Gamma_D}
 \left(6\frac{N'Z'}{A'}\,\mathrm{MeV\,fm}^2\right),
 \label{eq:trkpeak}
\end{equation}
where $N'=A'-Z'$ is the neutron number of the
decaying nucleus. The factor of
$6$~MeV~fm$^2$ corresponds to the conventional
Thomas-Reiche-Kuhn integrated photoabsorption
strength of $60$~MeV~mb, multiplied by $N'Z'/A'$.

The centroid $E_{\rm G}$ entering the statistical
gamma-emission kernel is associated with the
instantaneous decaying nucleus at each stage of the
evaporation cascade. It should therefore be
distinguished from the centroid of the directly
excited projectile electric dipole resonance
introduced in Eq.~(\ref{eq:cex}).

Gamma emission reduces the excitation energy
without modifying the neutron or proton numbers,
$
 U_{\rm daughter}=U-E_\gamma.
$
Consequently, electromagnetic decay competes with
particle evaporation and can increase the survival
probability of prefragments against further neutron
or charged-particle emission.

Among the constants entering the particle and
electromagnetic decay prescriptions, only
$k_{\rm ld}$, $f_\gamma$, and $\hbar\omega$ are
varied in the present analysis. These parameters
control, respectively, the density of accessible
nuclear states, the statistical electromagnetic
decay strength, and the effective Coulomb-barrier
penetrability. The remaining constants are fixed
at the values specified above.
The finite discretization of the excitation-energy
grid, incomplete nuclear mass information, and
the presence of unresolved decay channels introduce
additional uncertainties in the calculated residue
production probabilities.

\subsection{Cascade closure and unresolved branches}
For a neutron-abraded prefragment with mean excitation $x\epsilon$, a gamma-family law with input shape $k_h$ and scale $x\epsilon/k_h$ is used in the benchmark with $k_h=2$. Distinct implementation choices for independent holes can change this law. The cascade evolves mass, charge and excitation at each emitted-particle or gamma step. Unresolved tails or unavailable masses are tracked as a probability budget. Let $C_x=\int h_x(E^*)B_{CC}(E^*)\dif E^*$, and $U_x$ be the corresponding unresolved probability. A primary neutron-only abrasion event contributes to CC with probability $C_x$, neutron-only with probability $1-C_x-U_x$, and unresolved with probability $U_x$. Collective excitation of intact projectiles is treated in disjoint decay channels (charge, neutron-only, gamma-only or unresolved). Interval bounds in the direct benchmark are obtained by allocating unresolved probability; they do not represent credible or confidence intervals. The theoretical calibration instead uses two unit-interval unresolved-channel allocations, $\eta_{\rm tail}$ and $\eta_{\rm other}$.

The parametrization combines the different reaction mechanisms in a single forward calculation rather than assigning a separate arbitrary normalization to each measured
cross section. Table \ref{tab:coeff} lists the scan range and inferred values of the adjustable coefficients; the units identify which parameters are dimensionful. Only the reference prefragment excitation energy and, to a lesser extent, the energy dependence of Pauli blocking appear to exhibit appreciable marginal constraints.
This suggests that the current experimental database does not permit an independent extraction of the strengths of the individual reaction mechanisms.

\begin{table}[htbp]
\centering
\caption{Reaction-model parameters, ranges of the adopted
uniform prior distributions, and inferred posterior
medians with central 95\% credible intervals (CrI). The parameters $\eta_{\rm tail}$ and $\eta_{\rm other}$ are unit-interval unresolved-channel allocations. 
\label{tab:coeff}}
\small
\begin{tabular}{llcc}
\toprule
Coefficient & Unit & Prior range &
Posterior median [95\% CrI] \\
\midrule
$\alpha_{250}$       & --              & [0.055, 0.648] & 0.309 [0.073, 0.626] \\
$\beta_E$            & --              & [-1.39, 3.90]  & 2.94 [-0.229, 3.85] \\
$\beta_I$            & --              & [-4.95, 4.96]  & -1.83 [-4.78, 4.33] \\
$\beta_{NN}$         & $\mathrm{fm}^2$ & [0.008, 0.188] & 0.071 [0.010, 0.176] \\
$\lambda_F$          & --              & [0.060, 0.946] & 0.537 [0.093, 0.919] \\
$\lambda_e$          & --              & [0.052, 0.937] & 0.520 [0.096, 0.913] \\
$\lambda_C$          & --              & [0.615, 1.34]  & 0.947 [0.635, 1.32] \\
$\kappa_Q$           & --              & [0.109, 1.89]  & 0.771 [0.141, 1.75] \\
$f_{E1}$             & --              & [0.351, 1.77]  & 1.09 [0.408, 1.72] \\
$\epsilon_{48,0.15}$ & $\mathrm{MeV}$  & [4.72, 14.97]  & 6.74 [4.83, 11.85] \\
$\epsilon_A$         & $\mathrm{MeV}$  & [-7.87, 7.74]  & -2.18 [-7.59, 7.08] \\
$\epsilon_I$         & $\mathrm{MeV}$  & [-7.75, 7.85]  & 0.849 [-6.82, 7.24] \\
$k_{\rm ld}$         & $\mathrm{MeV}$  & [6.02, 9.98]   & 8.12 [6.16, 9.90] \\
$f_\gamma$           & --              & [0.503, 1.97]  & 1.27 [0.553, 1.93] \\
$\hbar\omega$        & $\mathrm{MeV}$  & [3.02, 4.96]   & 4.27 [3.15, 4.92] \\
$\eta_{\rm tail}$ & -- & [0.000, 1.00] & 0.392 [0.025, 0.954]  \\
$\eta_{\rm other}$ & -- & [0.000, 1.00] & 0.364 [0.022, 0.949] \\
\bottomrule
\end{tabular}
\end{table}

\clearpage
\end{document}